\documentclass[journal]{IEEEtran}

\usepackage{comment}
\usepackage{cite}
\usepackage{amsmath,amssymb,amsfonts,mathrsfs}
\usepackage{algorithm,algorithmic,setspace}
\usepackage{graphicx}
\usepackage{xcolor}
\usepackage{etoolbox} % for \AtEndEnvironment hooks
\usepackage{mathtools}
\usepackage{needspace}
\usepackage{empheq}
\IfFileExists{dsfont.sty}{\usepackage{dsfont}}{}
\usepackage{epstopdf}
\usepackage{graphics}
\usepackage[caption=false,font=footnotesize]{subfig}
\usepackage{url}
\usepackage[bookmarks=false,colorlinks=true,linkcolor=blue,citecolor=green,urlcolor=magenta]{hyperref}

\newtheorem{theorem}{Theorem}
\newtheorem{assumption}{Assumption}

\newtheorem{proposition}{Proposition}
\newtheorem{lemma}{Lemma}

\newtheorem{remark}{Remark}
\newtheorem{example}{Example}

\AtEndEnvironment{remark}{\hfill\ensuremath{\square}}
\AtEndEnvironment{example}{\hfill\ensuremath{\square}}

\makeatletter
\@ifundefined{proof}{\def\proof{\noindent\hspace{2em}{\itshape Proof: }}}{}
\makeatother
\makeatletter
\@ifundefined{proof}{%
}{%
  \let\oldproof\proof
  \renewcommand{\proof}[1]{\oldproof{#1\hfill\ensuremath{\blacksquare}}}
}
\makeatother

\DeclareMathOperator{\tr}{tr}
\DeclareMathOperator{\dom}{dom}
\DeclareMathOperator{\diag}{diag}
\DeclareMathOperator{\crit}{crit}

\DeclareMathOperator{\Hess}{Hess}
\DeclareMathOperator{\NGap}{NG}
\newcommand{\T}{^{\top}}

\newcommand{\SO}{\mathrm{SO}(3)}
\newcommand{\R}{\mathbb{R}}
\newcommand{\Ra}{\mathcal{R}_a}
\newcommand{\Rb}{\boldsymbol{R}}
\newcommand{\Tc}{\mathcal{T}}
\newcommand{\Ec}{\mathcal{E}}
\newcommand{\X}{\mathcal{X}}
\newcommand{\Hc}{\mathcal{H}}
\newcommand{\G}{\mathcal{G}}
\newcommand{\Nc}{\mathcal{N}}
\newcommand{\V}{\mathcal{V}}
\newcommand{\A}{\mathcal{A}}
\newcommand{\B}{\mathbb{B}}
\newcommand{\Jh}{\hat{J}}
\newcommand{\Phih}{\hat{\Phi}}

\allowdisplaybreaks

\title{Distributed Hybrid Feedback for Global Nash Equilibrium Seeking in Attitude Games on $\mathrm{SO}(3)$}

\author{Abdelhamid Tayebi, \IEEEmembership{Fellow, IEEE}, Yiliang Li, Miaomiao Wang, and June Feng
	 \thanks{A. Tayebi is with the Department of Electrical and Computer Engineering, Lakehead University, Thunder Bay, ON P7B 5E1, Canada. (e-mail: {\tt\small atayebi@lakeheadu.ca}). M. Wang is with the School of Artificial Intelligence and Automation, Huazhong University of Science and Technology, Wuhan 430074, China (e-mail: {\tt\small mmwang@hust.edu.cn}).}
    \thanks{Y. Li, J. Feng and A. Tayebi are with the School of Mathematics, Shandong University, Jinan, Shandong 250100, P.R. China (e-mail: {\tt\small liyiliang1994@126.com, fengjune@sdu.edu.cn}).}
}%

\begin{document}

\maketitle

\begin{abstract}
We consider noncooperative games among rigid-body systems, in which the cost of each system depends on its own attitude in $\mathrm{SO}(3)$ and on those of its neighbors. Since $\mathrm{SO}(3)$ is not contractible, no time-invariant smooth vector field can render a Nash equilibrium (NE) globally asymptotically stable. We propose a distributed hybrid feedback for weighted potential games on $\mathrm{SO}(3)$, where each player uses a feedback based on the gradients of its transformed cost and can reset an auxiliary state so that its transformed attitude jumps to a best response. Under a synergy-gap condition, we show that the NE is uniformly globally asymptotically stable. We also propose a smoothing mechanism to make the torques of the rigid-body systems continuous, while preserving the stability property for sufficiently large filter gains. For the subclass in which each player tracks a private target attitude, we provide explicit conditions that guarantee the synergy-gap condition, and hence the uniform global asymptotic stability of the NE. For a single player, the proposed feedback reduces to a hybrid feedback for the global attitude stabilization of a rigid body.
\end{abstract}


%=======================
\section{Introduction}
%===================================
Many decisions taken by autonomous systems are orientations. Examples include a spacecraft aiming an imaging instrument at a target, an aerial vehicle orienting a camera or an antenna, and networked cameras adjusting their viewing directions. When each system chooses its orientation to optimize an objective that depends on the orientations of the other systems, the natural model is a noncooperative game in which each player's strategy space is the rotation group $\SO$. The natural solution concept is the Nash equilibrium (NE), an attitude profile from which no player can lower its cost by changing its own attitude alone. Game formulations are also a design tool for cooperative control, where problems such as consensus and sensor coverage are formulated as potential games \cite{marden09}.

Distributed NE seeking is well developed for games on Euclidean spaces, with extremum seeking, consensus-based designs, passivity-based schemes and hybrid methods \cite{frihauf12,ye17,gadjov19,depersis19,poveda23,ochoa24}, as well as algorithms for multi-integrator and Euler--Lagrange agents \cite{romano20,deng19}. Many global convergence guarantees in this setting rely on convex strategy sets and on monotonicity of the pseudo-gradient \cite{rosen65}, which implies convexity of each differentiable cost in the corresponding player's own strategy. These assumptions do not extend directly to attitude games on $\SO$. Indeed, $\SO$ is not a convex subset of $\R^{3\times3}$, and every smooth geodesically convex function on a compact, connected Riemannian manifold without boundary is constant \cite{yau74}. Hence, the cost of a player cannot be geodesically convex in its own attitude. On Riemannian manifolds, NE existence has been studied under geodesic convexity \cite{kristaly14} and through fixed-point arguments \cite{kosowsky23}, while Riemannian game dynamics have been investigated in \cite{mertikopoulos18}. The work in \cite{abdelgalil26} develops an intrinsic theory of gradient play dynamics on manifolds for multi-agent systems evolving on smooth manifolds and characterizes the local exponential stability of its equilibria, extending the work of \cite{ratliff16}. In a related direction, \cite{meng25} designs a distributed geometric NE-seeking controller for a monotone attitude--position formation game on $\mathrm{SE}(3)$.

On $\SO$, the global behaviour of NE seeking is constrained by topology. No time-invariant feedback with a smooth vector field renders an isolated attitude globally asymptotically stable \cite{bhat00}. Hence, smooth NE-seeking dynamics, including those of \cite{abdelgalil26}, provide only local or almost global guarantees on $\SO^N$. Even with discontinuous feedback, arbitrarily small measurement noise can prevent convergence to the desired attitude \cite{mayhew11}. For a single rigid-body system, the obstruction has been overcome by hybrid feedback, with synergistic potential functions \cite{mayhew13,berkane17a,berkane17b} or with the construction of \cite{wang22}. In \cite{wang22}, the feedback is evaluated at the attitude composed with a rotation about a fixed axis, whose angle is a scalar auxiliary state with hybrid dynamics. This construction has been extended to vector-valued auxiliary states under a synergy-gap condition \cite{wang24} and to attitude synchronization on undirected trees \cite{boughellaba26}. Hybrid feedback has also been used for global optimization on manifolds \cite{ochoa25,baradaran18}, and, in \cite{baradaran18}, for weighted potential games, with centralized jumps of the joint strategy.

Global NE seeking in attitude games raises two difficulties. First, all partial gradients of the costs can vanish at a profile where some player could still lower its cost by changing its own attitude. This player must detect this opportunity using only its own cost and the attitudes of its neighbors. Second, a correction of one player changes the costs of its neighbors. Simultaneous corrections must therefore not interfere with one another, so that a single Lyapunov function decreases at every correction.

This paper resolves these difficulties for weighted potential games. Each player uses a feedback based on the gradients of its transformed cost, obtained by evaluating its cost at attitudes transformed by some auxiliary states. A player resets its auxiliary state, so that its transformed attitude jumps to a best response, when the guaranteed decrease of its transformed cost reaches a threshold. Under a synergy-gap condition, which implies uniqueness of the NE, some player can make such a reset at every stationary profile other than the NE. Uniqueness is a property of the game, and not of the feedback. It is guaranteed under some conditions on the coupling between the players, as quantified by the conditions in Section~\ref{sec:conditions}. Otherwise, a game can have several NE, none of which is then globally asymptotically stable. Since neighboring players do not reset at the same jump, every reset decreases, by at least a fixed amount, a common function that does not increase along the flows, so that only finitely many resets occur before the closed loop flows to the NE.

The main contributions are as follows:
\begin{enumerate}
\item \textit{Global NE seeking for games on $\SO$:} For weighted potential games on $\SO$, we propose a distributed hybrid feedback with best-response resets that, under a synergy-gap condition, guarantees uniform global asymptotic stability of the NE for kinematic and rigid-body agents (Theorems~\ref{thm:gas} and~\ref{thm:rigid}). We also propose a smoothing mechanism for the rigid-body agents that yields continuous torques, and uniform global asymptotic stability is preserved for large enough filter gains (Theorem~\ref{thm:smooth}).
\item \textit{Verifiable conditions for games with individual targets:} For the subclass of attitude games with individual targets, we derive explicit conditions, for general interactions (Theorem~\ref{thm:unique}) and for interactions affine in each player's own attitude (Theorem~\ref{thm:contr}), that ensure the synergy-gap condition, and hence the uniqueness and the uniform global asymptotic stability of the NE for kinematic and rigid-body agents.
\item \textit{Global attitude stabilization of a rigid body:} For a single player, \textit{i.e.,} $N=1$, the proposed feedback becomes a hybrid feedback for the global attitude stabilization of a rigid body.
\end{enumerate}

\begin{comment}
The paper is organized as follows. Section~\ref{sec:prelim} gives the notation and preliminaries. The problem formulation and the classes of games considered in this paper are given in Section~\ref{sec:problem}. Section~\ref{sec:hybrid} is devoted to the design and stability analysis of the proposed hybrid feedback for games on $\SO$. Section~\ref{sec:conditions} provides verifiable conditions for games with individual targets. Section~\ref{sec:single} treats the global attitude stabilization of a single rigid body. Section~\ref{sec:sim} presents simulation results, and Section~\ref{sec:concl} concludes the paper.
\end{comment}

%===============================================
\section{Notation and preliminaries}\label{sec:prelim}
%==============================================================
The sets of real and natural numbers are denoted by $\R$ and $\mathbb{N}$, respectively, and $\mathbb{S}^n=\{x\in\R^{n+1}:\|x\|=1\}$. The Euclidean norm of a vector and the induced norm of a matrix are denoted by $\|\cdot\|$, and the Frobenius norm by $\|\cdot\|_F$. The $3\times3$ identity matrix is denoted by $I_3$, and $e_1,e_2,e_3$ are its columns. For $x\in\R^3$, $x^\times$ denotes the skew-symmetric matrix such that $x^\times y=x\times y$ for all $y\in\R^3$, and $\mathrm{vec}(\cdot)$ denotes the inverse of the map $(\cdot)^\times$, \textit{i.e.,} $\mathrm{vec}(x^\times)=x$. For $M\in\R^{3\times3}$, $\mathbb P_a(M)=(M-M\T)/2$ denotes the antisymmetric projection of $M$, and the composition map $\psi:=\mathrm{vec}\circ\mathbb P_a$ is such that, for $M=[m_{kl}]$, $\psi(M)=\frac12[m_{32}-m_{23},\,m_{13}-m_{31},\,m_{21}-m_{12}]\T$. For $M\in\R^{3\times3}$ and $x\in\R^3$, one has $\tr(Mx^\times)=-2x\T\psi(M)$. For a symmetric matrix $A\in\R^{3\times3}$, $A\succ0$ means that $A$ is positive definite, $\lambda_1(A)\le\lambda_2(A)\le\lambda_3(A)$ are its eigenvalues, repeated according to multiplicity, and $\mathscr{E}(A)$ is the set of its unit eigenvectors. The cardinality of a finite set $\mathcal S$ is denoted by $|\mathcal S|$.

\noindent{\bf Rotations:} The rotation by the angle $\alpha\in\R$ about the axis $u\in\mathbb{S}^2$ is given by the following Rodrigues formula:
\begin{equation}\label{eq:Ra}
\Ra(\alpha,u)=I_3+\sin\alpha\,u^\times+(1-\cos\alpha)(u^\times)^2=\exp(\alpha u^\times),
\end{equation}
where $\exp$ denotes the matrix exponential, also written $e^{(\cdot)}$. Hence, $e^{\xi^\times}=\Ra(\|\xi\|,\xi/\|\xi\|)$ for $\xi\in\R^3\setminus\{0\}$, and $e^{0}=I_3$. For $R_1,R_2\in\SO$, we define the distance
\begin{equation}\label{eq:dist}
d(R_1,R_2)=\arccos\Big(\frac{\tr(R_1\T R_2)-1}{2}\Big)\in[0,\pi],
\end{equation}
which is the angle $\alpha\in[0,\pi]$ such that $R_1\T R_2=\Ra(\alpha,u)$ for some $u\in\mathbb S^2$. The distance is bi-invariant, that is, $d(QR_1,QR_2)=d(R_1Q,R_2Q)=d(R_1,R_2)$ for all $Q\in\SO$. Moreover, since $R_1-R_2=R_1\big(I_3-\Ra(\alpha,u)\big)$, its singular values are $2\sin(\alpha/2)$, $2\sin(\alpha/2)$ and $0$. Hence,
\begin{equation}\label{eq:normdist}
\text{\small$\|R_1-R_2\|^2=2(1-\cos\alpha),\enskip\|R_1-R_2\|_F=\sqrt2\|R_1-R_2\|.$}
\end{equation}
For $Q\in\SO$, define $\B_\rho(Q)=\{R\in\SO:d(R,Q)\le\rho\}$. For $0\le\rho<\pi/2$, any two attitudes $R,R'\in\B_\rho(Q)$ are connected by a rotation at a constant angular velocity that remains in $\B_\rho(Q)$, \textit{i.e.,} $R'=Re^{\xi^\times}$ for some $\xi\in\R^3$ such that $Re^{t\xi^\times}\in\B_\rho(Q)$ for all $t\in[0,1]$ \cite[Lemma~7]{hartley13}.

\noindent{\bf Gradients and Hessians:} For an integer $N\ge1$, $\Rb=(R_1,\ldots,R_N)\in\SO^N$ and $\xi=(\xi_1,\ldots,\xi_N)\in\R^{3N}$, let $\Rb e^{t\xi^\times}=\big(R_1e^{t\xi_1^\times},\ldots,R_Ne^{t\xi_N^\times}\big)$. For a twice differentiable function $f:\SO^N\to\R$, the gradient $\nabla f(\Rb)\in\R^{3N}$ and the Hessian quadratic form are defined, for all $\xi\in\R^{3N}$, by
\begin{align}
\xi\T\nabla f(\Rb)&=\frac{d}{dt}f\big(\Rb e^{t\xi^\times}\big)\Big|_{t=0},\label{eq:grad}\\
\Hess f(\Rb)[\xi]&=\frac{d^2}{dt^2}f\big(\Rb e^{t\xi^\times}\big)\Big|_{t=0}.\label{eq:hessdef}
\end{align}
These are the Riemannian gradient and Hessian, expressed in body coordinates, for the metric $\langle R\xi^\times,R\eta^\times\rangle_R=\xi\T\eta$, $\xi,\eta\in\R^3$, which has the geodesics $t\mapsto Re^{t\xi^\times}$ \cite{absil08}. With a slight abuse of notation, $\Hess f(\Rb)$ also denotes the symmetric matrix in $\R^{3N\times3N}$ such that $\Hess f(\Rb)[\xi]=\xi\T\Hess f(\Rb)\,\xi$ for all $\xi\in\R^{3N}$. 
The partial gradient $\nabla_{R_i}f(\Rb)\in\R^3$ is the $i$th block of $\nabla f(\Rb)$. The parentheses in $(\nabla_{R_i}f)(\Rb')$ indicate that the gradient is computed before $\Rb'$ is substituted.
For a function $g$ of $(\Rb,\theta)\in\SO^N\times\R^{3N}$, with $\theta=(\theta_1,\ldots,\theta_N)$, the partial gradient $\nabla_{R_i}g(\Rb,\theta)$ is defined in the same way, with $\theta$ fixed, and the partial gradient $\nabla_{\theta_i}g(\Rb,\theta)\in\R^3$ is the usual Euclidean gradient with respect to $\theta_i$, \textit{i.e.,} for all $\eta\in\R^3$,
\begin{equation*}
\eta\T\nabla_{\theta_i}g(\Rb,\theta)=\frac{d}{dt}g(\Rb,\theta_1,\ldots,\theta_i+t\eta,\ldots,\theta_N)\Big|_{t=0}.
\end{equation*}
The \emph{critical points} of $f$, or of $g$, are the points at which all its partial gradients vanish, and $\crit f$ and $\crit g$ denote the sets of these points.

Since $\Rb(t)\in\SO^N$ satisfies $\dot R_i=R_i\omega_i^\times$ for some $\omega_i\in\R^3$, $i=1,\ldots,N$, one has, from \eqref{eq:grad},
\begin{equation}\label{eq:chain}
\frac{d}{dt}f\big(\Rb(t)\big)=\sum_{i=1}^N\omega_i\T\nabla_{R_i}f\big(\Rb(t)\big),
\end{equation}
to which the terms $\dot\theta_i\T\nabla_{\theta_i}g$ are added for a function $g$ of $(\Rb,\theta)$. For $Q\in\SO$ and $x\in\R^3$, one has $(Qx)^\times=Qx^\times Q\T$, so that $x^\times Q=Q(Q\T x)^\times$. For $M\in\R^{3\times3}$, using the facts $\tr(Mx^\times)=-2x\T\psi(M)$ and $(x^\times)^2=xx\T-\|x\|^2I_3$, the function $h(R)=\tr(MR)$ on $\SO$ satisfies
\begin{equation}\label{eq:trace}
\begin{aligned}
\nabla h(R)&=-2\psi(MR),\\
\Hess h(R)&=\tfrac12\big(MR+(MR)\T\big)-\tr(MR)I_3,
\end{aligned}
\end{equation}

\noindent{\bf Hybrid systems:} We use the framework of \cite{goebel12}. A hybrid system $\Hc$ with state $x$ in a closed set $\X$ has the form
\begin{equation}\label{eq:hs}
\Hc:\quad\begin{cases}\dot x=F(x), & x\in C,\\ x^+\in G(x), & x\in D,\end{cases}
\end{equation}
with flow set $C\subset\X$, flow map $F$, jump set $D\subset\X$ and jump map $G$. Solutions are defined on hybrid time domains $\dom x\subset\R_{\ge0}\times\mathbb N$. A solution is maximal if it cannot be extended, and complete if $\dom x$ is unbounded. The system $\Hc$ satisfies the \emph{hybrid basic conditions} if $C$ and $D$ are closed, $F$ is continuous on $C$, and $G$ is outer semicontinuous and locally bounded on $D$, with nonempty values. For a compact set $\A\subset\X$, $|x|_\A$ is the Euclidean distance from $x$ to $\A$, with $\X$ embedded in a Euclidean space. The set $\A$ is \emph{uniformly globally asymptotically stable} (UGAS) if every maximal solution is complete and there is a class-$\mathcal{KL}$ function $\varrho$ such that every solution satisfies $|x(t,j)|_\A\le\varrho(|x(0,0)|_\A,t+j)$ for all $(t,j)\in\dom x$.

\noindent{\bf Games:} A game $\Gamma=\big(\V,\SO,(J_i)_{i\in\V}\big)$ consists of the players $\V=\{1,\ldots,N\}$, the strategy space $\SO$ of each player, and smooth costs $J_i:\SO^N\to\R$. For a profile $\Rb=(R_1,\ldots,R_N)\in\SO^N$, \textit{i.e.,} a joint strategy of all players, let $\Rb_{-i}$ denote the attitudes of the players other than $i$, so that $\Rb=(R_i,\Rb_{-i})$. A profile $\Rb^\ast$ is a \emph{Nash equilibrium} (NE) if
\begin{equation}\label{eq:NE}
J_i(R_i^\ast,\Rb_{-i}^\ast)\le J_i(R_i,\Rb_{-i}^\ast),\quad\forall i\in\V,\ \forall R_i\in\SO.
\end{equation}
For $i\in\V$ and $\Rb\in\SO^N$, define the \emph{best-response gap} $\NGap_i(\Rb)$, the largest decrease of the cost of player $i$ that a change of its own attitude can achieve, and the \emph{Nash gap} $\NGap(\Rb)$, the largest of these gaps, by
\begin{equation}\label{eq:NG}
\begin{aligned}
\NGap_i(\Rb)&=J_i(\Rb)-\min_{R_i'\in\SO}J_i(R_i',\Rb_{-i}),\\
\NGap(\Rb)&=\max_{i\in\V}\NGap_i(\Rb).
\end{aligned}
\end{equation}
Each $\NGap_i(\Rb)$ is nonnegative. For $i\in\V$ and $\Rb_{-i}\in\SO^{N-1}$, define the set of \emph{best responses} of player $i$ to $\Rb_{-i}$ by
\begin{equation}\label{eq:BR}
\mathrm{BR}_i(\Rb_{-i})=\big\{R_i'\in\SO:\ \NGap_i(R_i',\Rb_{-i})=0\big\}.
\end{equation}
This set is nonempty, since $J_i(\cdot,\Rb_{-i})$ is continuous and $\SO$ is compact. From \eqref{eq:NE} and \eqref{eq:NG}, $\Rb$ is a NE if and only if $\NGap(\Rb)=0$. The game is a \emph{weighted potential game} \cite{monderer96} if there exist $w_i>0$ and $\Phi:\SO^N\to\R$ such that
\begin{equation}\label{eq:wpot}
\Phi(R_i',\Rb_{-i})-\Phi(\Rb)=w_i\big(J_i(R_i',\Rb_{-i})-J_i(\Rb)\big)
\end{equation}
for all $i\in\V$, $\Rb=(R_i,\Rb_{-i})\in\SO^N$ and $R_i'\in\SO$. In such a game, every global minimizer of $\Phi$ is a NE, and $\nabla_{R_i}\Phi=w_i\nabla_{R_i}J_i$. At a NE $\Rb$, each $R_i$ minimizes $J_i(\cdot,\Rb_{-i})$ on $\SO$, so that $\nabla_{R_i}\Phi(\Rb)=w_i\nabla_{R_i}J_i(\Rb)=0$ for all $i\in\V$. Hence, every NE is a critical point of $\Phi$.

%======================================================
\section{Problem formulation}\label{sec:problem}
%=================================================
The $N$ players are rigid-body systems that interact over a fixed undirected graph $\G=(\V,\Ec)$, where $\Ec$ is a set of unordered pairs $\{i,j\}$ with $i\neq j$. The neighbor set of player $i$ is $\Nc_i=\{j\in\V:\{i,j\}\in\Ec\}$, and its \emph{degree} $d_i=|\Nc_i|$ is the number of its neighbors. Two models of the players are considered. \emph{Kinematic agents} are governed by the attitude kinematics
\begin{equation}\label{eq:kin}
\dot R_i=R_i\,\omega_i^\times,
\end{equation}
with the body angular velocity $\omega_i\in\R^3$ as control input. \emph{Rigid-body agents} are governed by the attitude kinematics and the rigid-body dynamics
\begin{equation}\label{eq:rigid}
\dot R_i=R_i\,\omega_i^\times,\qquad M_i\dot\omega_i=M_i\omega_i\times\omega_i+\tau_i,
\end{equation}
with the inertia matrix $M_i=M_i\T\succ0$ and the torque $\tau_i\in\R^3$ as control input. Player $i$ measures its own attitude and angular velocity and knows its own cost, but not the costs of the other players. Communication takes place over the edges of $\G$, in both directions, \textit{i.e.,} player $i$ exchanges data with each neighbor $j\in\Nc_i$. Each player knows its index $i\in\V$ and those of its neighbors. The objective is to design a hybrid feedback that renders the NE globally asymptotically stable.

\subsection{Games on $\SO$}\label{sec:games}
In the general class of games considered in this paper, the strategy of player $i$ is its attitude $R_i\in\SO$, generated by its control input, and its cost is a smooth function $J_i:\SO^N\to\R$ that satisfies the following assumptions:

\begin{assumption}\label{ass:pot}
The game $\Gamma$ is a weighted potential game, \textit{i.e.,} there exist weights $w_i>0$ and a smooth potential $\Phi:\SO^N\to\R$ such that \eqref{eq:wpot} holds.
\end{assumption}

\begin{assumption}\label{ass:loc}
The cost $J_i$ of each player $i$ depends only on its own attitude $R_i$ and those of its neighbors, $R_j$, $j\in\Nc_i$.
\end{assumption}

Under Assumption~\ref{ass:pot}, $\Phi$ attains its minimum on the compact set $\SO^N$, so that $\Gamma$ has at least one NE. For $\Rb\in\SO^N$ and $i\in\V$, let $\Rb_{\Nc_i}=(R_j)_{j\in\Nc_i}$ denote the attitudes of the neighbors of player $i$. From Assumption~\ref{ass:loc}, $J_i(\Rb)$ depends on $\Rb_{-i}$ only through $\Rb_{\Nc_i}$, and so do $\NGap_i(\Rb)$ and $\mathrm{BR}_i(\Rb_{-i})$. With a slight abuse of notation, we write $J_i(\Rb)=J_i(R_i,\Rb_{\Nc_i})$ and $\NGap_i(\Rb)=\NGap_i(R_i,\Rb_{\Nc_i})$, and the same convention is used for the other functions of $\Rb_{-i}$ that depend only on $\Rb_{\Nc_i}$. In particular, the set of best responses of player $i$ to the attitudes $\Rb_{\Nc_i}$ of its neighbors is
\begin{equation*}
\mathrm{BR}_i(\Rb_{\Nc_i})=\big\{R_i'\in\SO:\ \NGap_i(R_i',\Rb_{\Nc_i})=0\big\}.
\end{equation*}
The local dependence of the costs means that only neighbor information is needed. Consequently, no connectivity assumption on $\G$ is required. 
%In partial-decision-information formulations, decisions that affect a player's cost may be unavailable locally and must be estimated through communication \cite{ye17,gadjov19}.

\subsection{Games on $\SO$ with individual targets}\label{sec:targets}
We now introduce the subclass of \emph{attitude games with individual targets}, in which each player tracks a private target attitude and player $i$ has the cost
\begin{align}
J_i(\Rb)&=V_i(R_i)+\kappa\sum_{j\in\Nc_i}\ell_{ij}(R_i,R_j),\label{eq:cost}\\
V_i(R_i)&=\tr\big(A_i(I_3-R_{d,i}\T R_i)\big),\label{eq:private}
\end{align}
where $R_{d,i}\in\SO$ is the private target of player $i$, $A_i=A_i\T\in\R^{3\times3}$ is positive definite, $\kappa\ge0$ is a coupling factor, the same for all players, and the interaction terms $\ell_{ij}:\SO\times\SO\to\R$ are smooth. The interaction terms are assumed to satisfy, for some weights $w_i>0$, $i\in\V$,
\begin{equation}\label{eq:symm}
w_i\ell_{ij}(R_i,R_j)=w_j\ell_{ji}(R_j,R_i),\qquad R_i,R_j\in\SO,
\end{equation}
for every $\{i,j\}\in\Ec$. Since the cost \eqref{eq:cost} of player $i$ depends only on $R_i$ and $R_j$, $j\in\Nc_i$, Assumption~\ref{ass:loc} holds. Moreover, from \eqref{eq:symm}, Assumption~\ref{ass:pot} holds with the potential
\begin{equation}\label{eq:potential}
\Phi(\Rb)=\sum_{i\in\V}w_iV_i(R_i)+\frac{\kappa}{2}\sum_{i\in\V}\sum_{j\in\Nc_i}w_i\ell_{ij}(R_i,R_j).
\end{equation}
The attitude games with individual targets form a subclass of the games of Section~\ref{sec:games}.

\begin{example}[Sensor pointing with boresight separation]\label{ex:boresight}
Consider a team of rigid-body systems, such as Earth-observation spacecraft or camera platforms, each carrying a sensor whose boresight is the body-fixed unit vector $r_i\in\mathbb{S}^2$. Player $i$ is assigned a region to observe, encoded by a target attitude $R_{d,i}$, and the private cost \eqref{eq:private} measures the deviation of $R_i$ from $R_{d,i}$. Neighboring players also need to keep their boresights apart, for instance to reduce overlapping coverage or mutual interference, through the interaction
\begin{equation}\label{eq:boresight}
\ell_{ij}(R_i,R_j)=a_{ij}\,(R_ir_i)\T(R_jr_j),\qquad a_{ij}=a_{ji}>0,
\end{equation}
which is the cosine of the angle between the boresights of $i$ and $j$, weighted by $a_{ij}$. Condition \eqref{eq:symm} holds with $w_i=1$. When the targets of the neighbors are close, pointing accuracy and separation conflict. The profile of the targets is then in general not a NE, since a player can lower its cost by moving its boresight away from those of its neighbors. Since the NE depends on the costs of all players, whereas each player knows only its own cost and receives data only from its neighbors, no single player can compute it in general, which motivates a distributed NE-seeking feedback.
\end{example}

\subsection{Topological obstruction}\label{sec:obstruction}
No smooth, time-invariant vector field on $\SO^N\times\mathbb R^p$, $p\ge0$, can have a globally asymptotically stable equilibrium \cite{bhat00}. Thus, for the kinematic agents \eqref{eq:kin} and the rigid-body agents \eqref{eq:rigid}, smooth, time-invariant feedback cannot globally asymptotically stabilize a closed-loop equilibrium corresponding to a NE. For the kinematic agents, consider
\begin{equation}\label{eq:gp}
\omega_i=-k_i\nabla_{R_i}J_i(\Rb),\qquad k_i>0.
\end{equation}
Under Assumption~\ref{ass:pot}, since $\nabla_{R_i}J_i=w_i^{-1}\nabla_{R_i}\Phi$, the closed-loop equilibria are exactly the critical points of $\Phi$, which we call the \emph{stationary profiles} of $\Gamma$. If these critical points are all nondegenerate, the Morse inequalities imply that there are at least $4^N$ stationary profiles \cite{milnor63}. 
%For the attitude games with individual targets \eqref{eq:cost}, let $\kappa=0$, and let each $A_i$ have distinct eigenvalues and an orthonormal eigenbasis $v_{i,1},v_{i,2},v_{i,3}$. Then each private cost $V_i$ has exactly four critical points, the target $R_{d,i}$ and the three attitudes $R_{d,i}\Ra(\pi,v_{i,k})$, $k=1,2,3$. Consequently, the uncoupled game has exactly $4^N$ stationary profiles, and only the target profile is a NE.
%=================================================================
\section{Hybrid NE seeking for games on $\SO$}\label{sec:hybrid}
%==================================================================
\subsection{The transformed potential function}\label{sec:aug}
To overcome the topological obstruction, and following the vector-valued construction of \cite{wang24}, we associate to each player $i$ an auxiliary state $\theta_i\in\R^3$, which defines the rotation $Q(\theta_i)=\exp(\theta_i^\times)$. Let $\theta=(\theta_1,\ldots,\theta_N)\in\R^{3N}$, $x=(\Rb,\theta)\in\X:=\SO^N\times\R^{3N}$ and $x_i=(R_i,\theta_i)$, and define, as in \cite{wang22,wang24}, the transformed attitudes
\begin{equation}\label{eq:T}
\Tc_i(x)=R_iQ(\theta_i),\qquad \Tc(x)=\big(\Tc_1(x),\ldots,\Tc_N(x)\big),
\end{equation}
and the \emph{transformed costs} and the \emph{transformed potential function}
\begin{align}
\Jh_i(x)&=J_i\big(\Tc(x)\big)+\frac{\gamma_i}{2}\|\theta_i\|^2,\label{eq:Jhat}\\
\Phih(x)&=\Phi\big(\Tc(x)\big)+\sum_{i\in\V}\frac{w_i\gamma_i}{2}\|\theta_i\|^2,\label{eq:Phihat}
\end{align}
with the gains $\gamma_i>0$. At $\theta=0$, $\Tc(\Rb,0)=\Rb$, $\Jh_i(\Rb,0)=J_i(\Rb)$ and $\Phih(\Rb,0)=\Phi(\Rb)$.

The auxiliary states, unlike the attitudes, can jump, and each player uses feedback based on the gradients of its transformed cost \eqref{eq:Jhat} and resets its auxiliary state so that its transformed attitude jumps to a best response, as will be detailed later. The transformed costs form a weighted potential game with potential $\Phih$, which decreases at every reset. The potential $\Phih$, shifted by a constant, will be used as a common Lyapunov function for the flows and the jumps, as will be shown in Section~\ref{sec:gas}.

Let $\Tc_{\Nc_i}(x)=(\Tc_j(x))_{j\in\Nc_i}$ denote the transformed attitudes of the neighbors of player $i$ and $x^{\theta_i\leftarrow\vartheta}$ denote $x$ with $\theta_i$ replaced by $\vartheta\in\R^3$, and define
\begin{equation}\label{eq:Ups}
\Upsilon(\vartheta):=\int_0^1\exp(-s\vartheta^\times)\,ds\in\R^{3\times3},\qquad\vartheta\in\R^3.
\end{equation}
Using the Rodrigues formula \eqref{eq:Ra}, one obtains
\begin{equation*}
\Upsilon(\vartheta)\T=I_3+\frac{1-\cos\|\vartheta\|}{\|\vartheta\|^2}\,\vartheta^\times+\frac{\|\vartheta\|-\sin\|\vartheta\|}{\|\vartheta\|^3}\,(\vartheta^\times)^2
\end{equation*}
for $\vartheta\neq0$, and $\Upsilon(0)\T=I_3$.
A set $\mathcal S\subset\V$ of players is called \emph{independent} if no two of its elements are neighbors.
\begin{lemma}\label{lem:aug}
Under Assumptions~\ref{ass:pot} and~\ref{ass:loc}, the following statements hold.
\begin{enumerate}
\item[(i)] If $\mathcal S\subset\V$ is independent and $x,x'\in\X$ satisfy $x_j'=x_j$ for all $j\notin\mathcal S$, then
\begin{equation}\label{eq:indep}
\Phih(x')-\Phih(x)=\sum_{i\in\mathcal S}w_i\big(\Jh_i(x')-\Jh_i(x)\big).
\end{equation}
\item[(ii)] For all $x\in\X$ and $i\in\V$,
\begin{align}
\nabla_{R_i}\Phih&=w_i\nabla_{R_i}\Jh_i,\qquad\nabla_{\theta_i}\Phih=w_i\nabla_{\theta_i}\Jh_i,\label{eq:gradPhih}\\
\nabla_{R_i}\Jh_i(x)&=Q(\theta_i)\,(\nabla_{R_i}J_i)\big(\Tc(x)\big),\label{eq:gradRJ}\\
\nabla_{\theta_i}\Jh_i(x)&=\Upsilon(\theta_i)\T(\nabla_{R_i}J_i)\big(\Tc(x)\big)+\gamma_i\theta_i.\label{eq:dthJ}
\end{align}
\item[(iii)] The critical points of $\Phih$ are the points $(\Rb,0)$ with $\Rb\in\crit\Phi$, \textit{i.e.,} $\crit\Phih=(\crit\Phi)\times\{0\}$.
\item[(iv)] The NE of the game with costs $\Jh_i$, $i\in\V$, are the points $(\Rb,0)$ with $\Rb$ a NE of $\Gamma$, and the global minimizers of $\Phih$ are the points $(\Rb,0)$ with $\Rb$ a global minimizer of $\Phi$.
\end{enumerate}
\end{lemma}
\proof{See Appendix~\ref{app:aug}.}

From Lemma~\ref{lem:aug}(iv), seeking a NE of the game with the transformed costs is equivalent to seeking a NE of $\Gamma$, which is recovered at $\theta=0$.

\subsection{Best-response resets}\label{sec:br}
At a stationary profile $\Rb$ that is not a NE, some player $i$ has a positive best-response gap $\NGap_i(\Rb)$. To move $\Tc_i(x)=R_iQ(\theta_i)$ to a chosen best response $R_i'\in\mathrm{BR}_i(\Tc_{\Nc_i}(x))$, player $i$ \emph{resets} its auxiliary state $\theta_i$ to $\vartheta_i$, \textit{i.e.,} $\theta_i^+=\vartheta_i$. The admissible values of $\theta_i^+$ form the \emph{reset set} given by
\begin{equation}\label{eq:Gammai}
\begin{split}
\Psi_i(x)=\big\{&\vartheta\in\R^3:\ \|\vartheta\|\le\pi,~R_iQ(\vartheta)\in\mathrm{BR}_i(\Tc_{\Nc_i}(x))\big\}.
\end{split}
\end{equation}
One solution for $\vartheta_i$ can be obtained by solving the following minimization problem:
\begin{equation*}
\min_{\vartheta\in\R^3}\|\vartheta\|\quad\text{subject to}\quad Q(\vartheta)=\tilde R_i,\qquad\tilde R_i:=R_i\T R_i'.
\end{equation*}
Let $\alpha=d(R_i,R_i')\in[0,\pi]$. A minimizer is given by
\begin{equation}\label{eq:resetval}
\vartheta_i=\begin{cases}0, & \alpha=0,\\[2pt]
\dfrac{\alpha}{\sin\alpha}\,\psi(\tilde R_i), & 0<\alpha<\pi,\\[6pt]
\pi u, & \alpha=\pi,\end{cases}
\end{equation}
where $u$ is any unit eigenvector of $\tilde R_i$ for the eigenvalue $1$. Indeed, since $\alpha$ is the rotation angle of $\tilde R_i$, one has $\tilde R_i=\Ra(\alpha,n)$ for some $n\in\mathbb S^2$. From \eqref{eq:Ra}, $\psi(\tilde R_i)=\sin\alpha\,n$ and $\tilde R_in=n$. Hence, \eqref{eq:resetval} gives $\vartheta_i=\alpha n$ for $0<\alpha<\pi$ and $\vartheta_i=\pm\pi n$ for $\alpha=\pi$. For $\alpha=\pi$, both signs give the same rotation, since $\Ra(\pi,-n)=\Ra(\pi,n)$, and either may be used. Thus, in all cases, $Q(\vartheta_i)=\tilde R_i$ and $\|\vartheta_i\|=\alpha$. Moreover, from \eqref{eq:Ra}, $\tr Q(\vartheta)=1+2\cos\|\vartheta\|$ for all $\vartheta\in\R^3$. Hence, from \eqref{eq:dist}, every $\vartheta\in\R^3$ with $Q(\vartheta)=\tilde R_i$ satisfies
\begin{equation*}
\alpha=d\big(I_3,Q(\vartheta)\big)=\arccos(\cos\|\vartheta\|)\le\|\vartheta\|.
\end{equation*}
Since $\|\vartheta_i\|=\alpha$, $\vartheta_i$ in \eqref{eq:resetval} solves the minimization problem.

The set $\Psi_i(x)$ is nonempty, since $\vartheta_i$ in \eqref{eq:resetval} belongs to $\Psi_i(x)$ for every $R_i'\in\mathrm{BR}_i(\Tc_{\Nc_i}(x))$.

A reset of player $i$ alone to $\vartheta\in\Psi_i(x)$ leaves $\Tc_{\Nc_i}(x)$ unchanged and moves $\Tc_i(x)$ to $R_iQ(\vartheta)\in\mathrm{BR}_i(\Tc_{\Nc_i}(x))$. Since $R_iQ(\vartheta)$ minimizes $J_i(\cdot,\Tc_{\Nc_i}(x))$, it follows from \eqref{eq:NG} that
\begin{equation}\label{eq:Jdrop}
\begin{aligned}
&J_i\big(\Tc(x)\big)-J_i\big(R_iQ(\vartheta),\Tc_{\Nc_i}(x)\big)\\
&=J_i\big(\Tc(x)\big)-\min_{R\in\SO}J_i\big(R,\Tc_{\Nc_i}(x)\big)=\NGap_i\big(\Tc(x)\big).
\end{aligned}
\end{equation}
The reset also replaces the term $\gamma_i\|\theta_i\|^2/2$ of $\Jh_i$ by $\gamma_i\|\vartheta\|^2/2\le\gamma_i\pi^2/2$. Therefore, from \eqref{eq:Jhat} and \eqref{eq:Jdrop}, for all $x\in\X$ and $\vartheta\in\Psi_i(x)$,
\begin{equation}\label{eq:resetdec}
\begin{aligned}
\Jh_i(x)-\Jh_i(x^{\theta_i\leftarrow\vartheta})&=\NGap_i\big(\Tc(x)\big)+\frac{\gamma_i}{2}\big(\|\theta_i\|^2-\|\vartheta\|^2\big)\\
&\ge\mu_i(x),
\end{aligned}
\end{equation}
where
\begin{equation}\label{eq:mu}
\mu_i(x):=\NGap_i\big(\Tc(x)\big)+\frac{\gamma_i}{2}\big(\|\theta_i\|^2-\pi^2\big)
\end{equation}
is referred to as the \emph{reset gap}. Since $J_i(\Rb)=J_i(R_i,\Rb_{\Nc_i})$ from Assumption~\ref{ass:loc}, it follows from \eqref{eq:NG} that
\begin{equation*}
\NGap_i\big(\Tc(x)\big)=J_i\big(\Tc_i(x),\Tc_{\Nc_i}(x)\big)-\min_{R\in\SO}J_i\big(R,\Tc_{\Nc_i}(x)\big),
\end{equation*}
so that $\mu_i(x)$ depends only on $R_i$, $\theta_i$ and $\Tc_{\Nc_i}(x)$. Since $\NGap_i\ge0$, one has
\begin{equation}\label{eq:mueb}
\mu_i(x)\ge\frac{\gamma_i}{2}\big(\|\theta_i\|^2-\pi^2\big),\qquad x\in\X.
\end{equation}
For $x=(\Rb,0)$, one has
\begin{equation}\label{eq:muR0}
\mu_i(\Rb,0)=\NGap_i(\Rb)-\frac{\gamma_i\pi^2}{2},\qquad \Rb\in\SO^N.
\end{equation}
All $\vartheta\in\Psi_i(x)$ give the same first term of $\Jh_i$ after a reset of player $i$ alone, and the second term of  of $\Jh_i$ is then $\gamma_i\|\vartheta\|^2/2$. Hence, a reset value of smallest norm \eqref{eq:resetval} maximizes the decrease of $\Jh_i$.

Player $i$ is \emph{eligible} for a reset at $x$ if \eqref{eq:resetdec} guarantees that a reset of player $i$ alone decreases $\Jh_i$ by at least $\delta_i$, \textit{i.e.,} if $\mu_i(x)\ge\delta_i$, where the threshold $\delta_i>0$ is a design parameter. A larger $\delta_i$ gives a larger margin against errors in the computed reset gaps, but $\delta_i$ and $\gamma_i$ are limited by the synergy-gap condition, for which Section~\ref{sec:conditions} gives verifiable conditions.

\subsection{Hybrid control design}\label{sec:closedloop}
The flow and jump sets are defined from the reset gaps $\mu_i$ and the thresholds $\delta_i$ as follows:
\begin{align}
C&=\{x\in\X:\ \forall i\in\V,\ \mu_i(x)\le\delta_i\},\label{eq:C}\\
D&=\{x\in\X:\ \exists i\in\V,\ \mu_i(x)\ge\delta_i \}.\label{eq:D}
\end{align}
Since $J_i$ is continuous and $\SO$ is compact, $\mu_i$ is continuous. Hence, the non-strict inequalities in \eqref{eq:C} and \eqref{eq:D} make $C$ and $D$ closed, as required by the hybrid basic conditions. Let $I(x)=\{i\in\V:\mu_i(x)\ge\delta_i\}$ denote the set of players eligible for a reset at $x$. Defining $D$ through the reset gaps has two consequences. First, under a synergy-gap condition that will be discussed in Section~\ref{sec:gas}, the point $(\bar\Rb,0)$ belongs to $D$ for every undesired\footnote{An undesired stationary profile is a stationary profile other than the NE.} stationary profile $\bar\Rb$. Note that the test $\mu_i(x)\ge\delta_i$ does not require locating these profiles. As will be shown in \mbox{Section~\ref{sec:gas}}, each reset lowers $\Phih$, so that the number of resets is finite. Second, no reset occurs near a NE. Indeed, every NE $\Rb^\ast$ satisfies $\NGap_i(\Rb^\ast)=0$, so that, from \eqref{eq:muR0}, $\mu_i(\Rb^\ast,0)=-\gamma_i\pi^2/2<0$ for all $i\in\V$. Since $\mu_i$ is continuous, a neighborhood of $(\Rb^\ast,0)$ therefore contains no point of $D$.

Several players may be eligible for a reset at the same time. If no two resetting players are neighbors, the change of $\Phih$ at a jump is the weighted sum \eqref{eq:indep} of the changes of their transformed costs. If two neighbors reset at the same jump, the transformed cost of each of them also changes through the reset of the other. A decrease of $\Phih$ is then not guaranteed. Therefore, at a jump, the players of a nonempty independent subset of $I(x)$ reset. Let
\begin{equation*}
\Lambda(x)=\{\mathcal S\subset I(x):\ \mathcal S\neq\emptyset,\ \mathcal S\text{ independent}\}
\end{equation*}
be the family of such subsets. For $\mathcal S\in\Lambda(x)$, let
\begin{multline}\label{eq:ThetaS}
\Theta^+_{\mathcal S}(x)=\big\{\theta^+\in\R^{3N}:\ \theta_i^+\in\Psi_i(x),\ i\in\mathcal S,\\*
\theta_j^+=\theta_j,\ j\notin\mathcal S\big\}
\end{multline}
be the auxiliary states obtained when the players of $\mathcal S$ reset, and define $\Theta^+(x)=\bigcup_{\mathcal S\in\Lambda(x)}\Theta^+_{\mathcal S}(x)$. 

The control input of player $i$ is given by
\begin{equation}\label{eq:omega}
\omega_i=-k_i\,\nabla_{R_i}\Jh_i(x),\qquad x\in C,
\end{equation}
with $k_i>0$. The auxiliary states obey the following hybrid dynamics:
\begin{subequations}\label{eq:thetadyn}
\begin{align}
\dot\theta_i&=-h_i\,\nabla_{\theta_i}\Jh_i(x),&&x\in C,\ i\in\V,\label{eq:thetaflow}\\*
\theta^+&\in\Theta^+(x),&&x\in D,\label{eq:thetajump}
\end{align}
\end{subequations}
with $h_i>0$. The hybrid closed-loop system $\Hc_1$, with state $x=(\Rb,\theta)\in\X$, is given by
\begin{subequations}\label{eq:H1}
\begin{empheq}[left={\Hc_1:\empheqlbrace}]{align}
&\begin{aligned}
\dot R_i&=-k_i\,R_i\big[\nabla_{R_i}\Jh_i(x)\big]^\times\\
\dot\theta_i&=-h_i\,\nabla_{\theta_i}\Jh_i(x)
\end{aligned}&&x\in C,\ \ i\in\V,\label{eq:H1flow}\\*[3pt]
&\begin{aligned}
\Rb^+&=\Rb\\
\theta^+&\in\Theta^+(x)
\end{aligned}&&x\in D.\label{eq:H1jump}
\end{empheq}
\end{subequations}
Let $F(x)$ collect the right-hand sides of \eqref{eq:H1flow}, view $\X$ as a closed subset of $\R^{9N}\times\R^{3N}=\R^{12N}$, and define
\begin{equation}\label{eq:G}
G(x)=\bigcup_{\mathcal S\in\Lambda(x)}G_{\mathcal S}(x),\qquad G_{\mathcal S}(x)=\{\Rb\}\times\Theta^+_{\mathcal S}(x),
\end{equation}
so that $\Hc_1$ has the form \eqref{eq:hs} with data $(C,F,D,G)$.

\begin{figure}[t]
\centering
\includegraphics[width=\columnwidth]{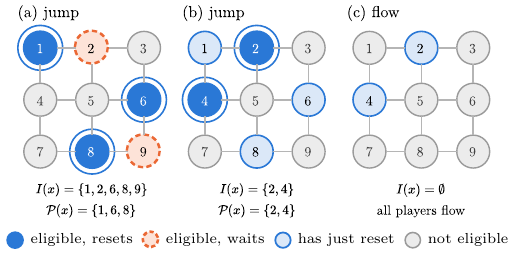}
\caption{(a) Players $1$, $2$, $6$, $8$ and $9$ are eligible for a reset. Players $1$, $6$ and $8$ reset. Players $2$ and $9$ wait, since each has an eligible neighbor with a smaller index. (b) After this jump, the reset gaps have changed, and players $2$ and $4$ are eligible and reset. (c) No player is eligible, and all players flow until a reset gap reaches its threshold.}
\label{fig:resetrule}
\end{figure}

One distributed choice of the resetting players is the \emph{local reset rule}, which lets an eligible player reset only if its index is smaller than those of all its eligible neighbors, that is,
\begin{equation}\label{eq:P}
\mathcal P(x)=\{i\in I(x):\ i<j\ \text{for all}\ j\in\Nc_i\cap I(x)\}.
\end{equation}
For $x\in D$, $\mathcal P(x)$ contains the player of $I(x)$ with the smallest index. No two players of $\mathcal P(x)$ are neighbors, since of two eligible neighbors only the one with the smaller index can belong to $\mathcal P(x)$. Fig.~\ref{fig:resetrule} illustrates this rule for nine players. To implement the feedback with the local reset rule, player $i$ receives from each neighbor $j\in\Nc_i$ its transformed attitude $\Tc_j(x)$ and its \emph{eligibility bit}, which indicates whether $j\in I(x)$. From \eqref{eq:gradRJ}--\eqref{eq:dthJ}, the input \eqref{eq:omega} and the flow \eqref{eq:thetaflow} become
\begin{align*}
\omega_i&=-k_iQ(\theta_i)\,g_i,\\
\dot\theta_i&=-h_i\big(\Upsilon(\theta_i)\T g_i+\gamma_i\theta_i\big),
\end{align*}
with $g_i=(\nabla_{R_i}J_i)\big(\Tc(x)\big)$, which, since $J_i(\Rb)=J_i(R_i,\Rb_{\Nc_i})$ from Assumption~\ref{ass:loc}, depends only on $\Tc_i(x)=R_iQ(\theta_i)$ and $\Tc_{\Nc_i}(x)$. Moreover, the reset gap $\mu_i(x)$ depends only on $R_i$, $\theta_i$ and $\Tc_{\Nc_i}(x)$, and so does the reset set \eqref{eq:Gammai}, which requires $R_iQ(\vartheta)\in\mathrm{BR}_i(\Tc_{\Nc_i}(x))$. Thus, player $i$ computes $\omega_i$, $\dot\theta_i$, $\mu_i(x)$ and $\Psi_i(x)$ from $R_i$, $\theta_i$ and $\Tc_{\Nc_i}(x)$ only. From \eqref{eq:P}, player $i$ decides whether $i\in\mathcal P(x)$ from its own eligibility and the eligibility bits of its neighbors. Algorithm~\ref{alg:agent} gives the resulting operations of player $i$. Since $\mathcal P(x)\in\Lambda(x)$ for all $x\in D$, the executions of Algorithm~\ref{alg:agent} are solutions of $\Hc_1$.

\begin{algorithm}[t]
\caption{Operations of player $i$ in hybrid NE seeking}\label{alg:agent}
\begin{algorithmic}[1]
\LOOP
\STATE send $\Tc_i(x)=R_iQ(\theta_i)$ to $\Nc_i$, obtain $\Tc_j(x)$ from every $j\in\Nc_i$, compute $R_i'\in\mathrm{BR}_i(\Tc_{\Nc_i}(x))$ and $\mu_i(x)$ from \eqref{eq:mu}, and send to $\Nc_i$ the eligibility bit indicating whether $\mu_i(x)\ge\delta_i$
\IF{$\mu_i(x)\ge\delta_i$ and $i<j$ for every $j\in\Nc_i$ with $\mu_j(x)\ge\delta_j$}
\STATE set $\theta_i\leftarrow\vartheta_i$, with $\vartheta_i$ in \eqref{eq:resetval} for $R_i'$
\ELSIF{$\mu_i(x)<\delta_i$}
\STATE apply $\omega_i$ in \eqref{eq:omega} and let $\theta_i$ evolve according to \eqref{eq:thetaflow}
\ENDIF
\ENDLOOP
\end{algorithmic}
\smallskip
\noindent At each jump, the players of $\mathcal P(x)$ in \eqref{eq:P} reset simultaneously from the data before the jump, and the other states are unchanged. Player $i$ flows when $\mu_i(x)<\delta_i$. Since the resets take no time, all players flow once $\mu_i(x)<\delta_i$ for all $i\in\V$.
\end{algorithm}

\subsection{Stability analysis}\label{sec:gas}
From the following lemma, the results of \cite{goebel12} on uniform asymptotic stability, completeness of solutions and robustness apply to $\Hc_1$.

\begin{lemma}\label{lem:local}
The hybrid system $\Hc_1$ satisfies the hybrid basic conditions.
\end{lemma}
\proof{See Appendix~\ref{app:local}.}

\smallskip
\textbf{\boldmath Decrease of $\Phih$.} We first evaluate the time derivative of the transformed potential $\Phih$ in \eqref{eq:Phihat} during the flows of $\Hc_1$. Using \eqref{eq:chain} and the kinematics \eqref{eq:kin}, one has
\begin{equation*}
\frac{d}{dt}\Phih(x)=\sum_{i\in\V}\Big(\omega_i\T\nabla_{R_i}\Phih(x)+\dot\theta_i\T\nabla_{\theta_i}\Phih(x)\Big).
\end{equation*}
From \eqref{eq:gradPhih}, the control \eqref{eq:omega} and the flow \eqref{eq:thetaflow} of $\theta_i$, every solution $x$ of $\Hc_1$ satisfies, during the flows,
\begin{multline}\label{eq:flowdecrease}
\frac{d}{dt}\Phih\big(x(t,j)\big)=-\Delta\big(x(t,j)\big)\le0,\\
\Delta(x):=\sum_{i\in\V}w_i\big(k_i\|\nabla_{R_i}\Jh_i(x)\|^2+h_i\|\nabla_{\theta_i}\Jh_i(x)\|^2\big)\\
=\sum_{i\in\V}w_i^{-1}\big(k_i\|\nabla_{R_i}\Phih(x)\|^2+h_i\|\nabla_{\theta_i}\Phih(x)\|^2\big).
\end{multline}
Hence, $\Phih$ is non-increasing over the flows and $\Delta$ and $F$ vanish exactly at the critical points of $\Phih$, which, according to Lemma~\ref{lem:aug}(iii), are the points $(\Rb,0)$ with $\Rb\in\crit\Phi$.

Consider a jump from $x\in D$ at which the players of $\mathcal S\in\Lambda(x)$ reset, \textit{i.e.,} $x^+\in G_{\mathcal S}(x)$. Since $\mathcal S$ is independent, $\Rb^+=\Rb$. Moreover, since $J_i(\Rb)=J_i(R_i,\Rb_{\Nc_i})$, \eqref{eq:Jhat} gives $\Jh_i(x)=J_i\big(\Tc_i(x),\Tc_{\Nc_i}(x)\big)+\gamma_i\|\theta_i\|^2/2$, which depends only on $x_i$ and $x_j$, $j\in\Nc_i$. Hence, one has
\begin{equation*}
\Jh_i(x^+)=\Jh_i\big(x^{\theta_i\leftarrow\theta_i^+}\big),\qquad i\in\mathcal S.
\end{equation*}
Therefore, with $\underline\delta=\min_{i\in\V}w_i\delta_i$, \eqref{eq:indep} and \eqref{eq:resetdec}, together with $\mu_i(x)\ge\delta_i$ for all $i\in\mathcal S$, yield
\begin{multline}\label{eq:jumpdecrease}
\Phih(x^+)-\Phih(x)=\sum_{i\in\mathcal S}w_i\big(\Jh_i(x^+)-\Jh_i(x)\big)\\
\le-\sum_{i\in\mathcal S}w_i\mu_i(x)\le-|\mathcal S|\,\underline{\delta},
\end{multline}
which shows that $\Phih$ decreases at each jump.

\smallskip
\textbf{Excluding undesired stationary profiles.} Let $\Rb^\ast$ be a NE of $\Gamma$, to be stabilized, and define $x^\ast=(\Rb^\ast,0)$. Note that a neighborhood of $x^\ast$ contains no point of $D$ and $F$ vanishes at every point $(\bar\Rb,0)$ with $\bar\Rb\in\crit\Phi$. Since the NE $\Rb^\ast$ belongs to $\crit\Phi$, $x^\ast$ is thus an equilibrium of $\Hc_1$, and so is every point $(\bar\Rb,0)$ with $\bar\Rb\in(\crit\Phi)\setminus\{\Rb^\ast\}$ that belongs to $C$. To exclude these equilibria, some player must satisfy $\mu_i(\bar\Rb,0)>\delta_i$, which places $(\bar\Rb,0)$ in $D\setminus C$.
 Then, from the continuity of $\mu_i$, a neighborhood of $(\bar\Rb,0)$ is contained in $D\setminus C$, where solutions cannot flow. Since $\mu_i(\bar\Rb,0)=\NGap_i(\bar\Rb)-\gamma_i\pi^2/2$ from \eqref{eq:muR0}, requiring $\mu_i(\bar\Rb,0)>\delta_i$ for some player $i$ at every $\bar\Rb\in(\crit\Phi)\setminus\{\Rb^\ast\}$ leads to the following counterpart, for games, of the synergy-gap condition in \cite{wang24}.

\smallskip
\textbf{Synergy-gap condition (SG):} Every $\bar\Rb\in(\crit\Phi)\setminus\{\Rb^\ast\}$ admits some $i\in\V$ with
\begin{equation}\label{eq:synergy}
\NGap_i(\bar\Rb)>\delta_i+\frac{\gamma_i\pi^2}{2}.
\end{equation}

As mentioned earlier, $\Phi$ has a global minimizer, which is a NE of $\Gamma$. Since every NE $\Rb$ belongs to $\crit\Phi$ and satisfies $\NGap_i(\Rb)=0$ for all $i\in\V$, (SG) excludes every NE other than $\Rb^\ast$. Hence, under (SG), $\Rb^\ast$ is the unique NE of $\Gamma$ and the unique global minimizer of $\Phi$.

\begin{remark}\label{rem:multine}
A game with several NE violates (SG). For every NE $\Rb$, all gradients and best-response gaps vanish at $(\Rb,0)$. Hence, each NE gives an equilibrium of $\Hc_1$, and none of them can be globally asymptotically stabilized under the proposed feedback. For attitude games with individual targets, whether several NE exist depends on the strength of the coupling relative to the private costs. As will be shown in Section~\ref{sec:conditions}, conditions on the coupling factor $\kappa$ ensure a unique NE.
\end{remark}

Let $\A_1=\{x^\ast\}$, and define
\begin{equation}\label{eq:W}
W(x)=\Phih(x)-\Phi(\Rb^\ast).
\end{equation}
Under (SG), $\Rb^\ast$ is the unique global minimizer of $\Phi$, so that, for all $x\in\X$, from \eqref{eq:W} and \eqref{eq:Phihat} one has
\begin{equation}\label{eq:Wbounds}
W(x)\ge\sum_{i\in\V}\frac{w_i\gamma_i}{2}\|\theta_i\|^2,
\end{equation}
and $W(x)>0$ for $x\neq x^\ast$.

We refer to the reset of the auxiliary state of one player as an \emph{individual reset}. At a jump, several players may reset, so that the number of jumps is at most the total number of individual resets.

\needspace{4\baselineskip}
\begin{theorem}\label{thm:gas}
Let Assumptions~\ref{ass:pot} and~\ref{ass:loc} and (SG) hold. Then $\A_1$ is UGAS for $\Hc_1$, the domain of every maximal solution is unbounded in the $t$ direction, and the total number of individual resets, and hence the number of jumps, along every solution $x$ of $\Hc_1$ is at most $W(x(0,0))/\underline\delta$, where $\underline\delta=\min_{i\in\V}w_i\delta_i$.
\end{theorem}
\proof{See Appendix~\ref{app:gas}.}

\begin{remark}[Robustness]\label{rem:robust}
Theorem~\ref{thm:gas}, with the hybrid basic conditions of Lemma~\ref{lem:local}, guarantees robustness of $\Hc_1$, with the set-valued jump map \eqref{eq:G}, in the semiglobal practical sense of \cite[Ch.~7]{goebel12}. For sufficiently small perturbations, such as measurement noise or errors in the computed best responses, solutions from a compact set converge to a neighborhood of $\A_1$ whose size vanishes with the perturbation. 
\end{remark}

\subsection{Rigid-body agents}\label{sec:rigid}
For the rigid-body agents \eqref{eq:rigid}, let the torque of player $i$ be
\begin{equation}\label{eq:torque}
\tau_i=-k_i\nabla_{R_i}\Jh_i(x)-K_i\omega_i,\qquad x\in C,
\end{equation}
with $k_i>0$, $K_i=K_i\T\succ0$ and $\nabla_{R_i}\Jh_i(x)$ in \eqref{eq:gradRJ}, and its auxiliary state obey \eqref{eq:thetadyn}, with $h_i>0$, where $\mu_i$, $C$, $D$ and $\Theta^+$ are evaluated at $x=(\Rb,\theta)$. Algorithm~\ref{alg:agent} then applies with $\tau_i$ in \eqref{eq:torque} in place of $\omega_i$ in line~6. Let $z=(\Rb,\omega,\theta)\in\mathcal Z:=\SO^N\times\R^{3N}\times\R^{3N}$, and define the flow and jump sets $C_2=\{z\in\mathcal Z:x\in C\}$ and $D_2=\{z\in\mathcal Z:x\in D\}$. The hybrid closed-loop system is given by
\begin{subequations}\label{eq:H2}
\begin{empheq}[left={\Hc_2:\empheqlbrace}]{alignat=2}
\dot R_i&=R_i\,\omega_i^\times&&\notag\\*
M_i\dot\omega_i&=M_i\omega_i\times\omega_i+\tau_i&\qquad&z\in C_2,\ i\in\V,\label{eq:H2flow}\\*
\dot\theta_i&=-h_i\,\nabla_{\theta_i}\Jh_i(x)&&\notag\\*[3pt]
\Rb^+&=\Rb&&\notag\\*
\omega^+&=\omega&&z\in D_2,\label{eq:H2jump}\\*
\theta^+&\in\Theta^+(x).&&\notag
\end{empheq}
\end{subequations}

\begin{theorem}\label{thm:rigid}
Let Assumptions~\ref{ass:pot} and~\ref{ass:loc} and (SG) hold. Then the set $\A_2=\{(\Rb^\ast,0,0)\}$ is UGAS for $\Hc_2$, the domain of every maximal solution is unbounded in the $t$ direction, and the total number of individual resets along every solution $z$ of $\Hc_2$ is at most $W_2(z(0,0))/\underline\delta$, where $\underline\delta=\min_{i\in\V}w_i\delta_i$ and, with $W$ in \eqref{eq:W},
\begin{equation}\label{eq:W2}
W_2(z)=W(x)+\sum_{i\in\V}\frac{w_i}{2k_i}\,\omega_i\T M_i\omega_i .
\end{equation}
\end{theorem}
\proof{See Appendix~\ref{app:rigid}.}

\subsection{Torque smoothing}\label{sec:smooth}
The torque \eqref{eq:torque} jumps at the resets, since $\nabla_{R_i}\Jh_i(x)$ depends on $\theta$. Following \cite{wang22}, these jumps can be moved one integrator away from the torque. Each player $i$ filters $\nabla_{R_i}\Jh_i(x)$ through a state $\zeta_i\in\R^3$ that does not jump, and applies the torque
\begin{subequations}\label{eq:smooth}
\begin{align}
\tau_i&=-k_i\zeta_i-K_i\omega_i,\label{eq:torquesmooth}\\
\dot\zeta_i&=-k_{\zeta,i}\big(\zeta_i-\nabla_{R_i}\Jh_i(x)\big),\qquad\zeta_i^+=\zeta_i,\label{eq:zeta}
\end{align}
\end{subequations}
with $k_i>0$, $K_i=K_i\T\succ0$ and $k_{\zeta,i}>0$, and with $\theta_i$ governed by \eqref{eq:thetadyn} for some $h_i>0$. Since $\zeta_i$ and $\omega_i$ do not jump, the torque \eqref{eq:torquesmooth} is continuous along every solution. Let $\nu_i=\max_{\Rb\in\SO^N}\|\nabla_{R_i}J_i(\Rb)\|$, $\mathcal Z_\zeta=\{\zeta\in\R^{3N}:\ \|\zeta_i\|\le\nu_i,\ i\in\V\}$ and $y=(z,\zeta)\in\mathcal Y:=\mathcal Z\times\mathcal Z_\zeta$. The hybrid closed-loop system $\Hc_3$ is given by \eqref{eq:H2} and \eqref{eq:smooth}, with the flow and jump sets $C_3=\{y\in\mathcal Y:\ x\in C\}$ and $D_3=\{y\in\mathcal Y:\ x\in D\}$. The filter states are initialized in $\mathcal Z_\zeta$.

\begin{theorem}\label{thm:smooth}
Let Assumptions~\ref{ass:pot} and~\ref{ass:loc} and (SG) hold. Then there exists $k_\zeta^\ast>0$ such that, if $k_{\zeta,i}\ge k_\zeta^\ast$ for all $i\in\V$, the set $\A_3=\{(\Rb^\ast,0,0,0)\}$ is UGAS for $\Hc_3$ relative to $\mathcal Y$, the domain of every maximal solution is unbounded in the $t$ direction, and the total number of individual resets along every solution is finite.
\end{theorem}
\proof{See Appendix~\ref{app:smooth}.}

%=====================================================================
\section{Verifiable conditions for games on $\SO$ with individual targets}\label{sec:conditions}
%=====================================================================
For the attitude games with individual targets of Section~\ref{sec:targets}, this section gives sufficient conditions under which the synergy-gap condition (SG) holds, so that the NE is unique and the results of Section~\ref{sec:hybrid} apply.

Due to the topology of $\SO^N$, an attitude game has several stationary profiles, at least $4^N$ when they are nondegenerate. However, the game may still have a single NE. For attitude games with individual targets, uniqueness depends on the private costs and the coupling. For $\kappa=0$, the target profile is the unique NE. In this case, however, the players are uncoupled. Under conditions that bound $\kappa$, which will be given in Theorem~\ref{thm:unique}, the NE remains unique, and $d(R_i^\ast,R_{d,i})$ is bounded above by a nondecreasing function of $\kappa$ that vanishes for $\kappa=0$. For larger $\kappa$, the coupling can create other NE. Theorems~\ref{thm:unique} and~\ref{thm:contr} provide conditions on $\kappa$, depending on the private-cost matrices, the graph degrees, the interaction bounds and the parameters $\delta_i$ and $\gamma_i$, under which the NE is unique and (SG) holds.

\subsection{General interactions}\label{sec:bounded}
From \eqref{eq:cost} and \eqref{eq:private}, the gradient of the cost of player $i$ with respect to its attitude is given by
\begin{equation}\label{eq:gradJ}
\nabla_{R_i}J_i(\Rb)=\nabla V_i(R_i)+\kappa\sum_{j\in\Nc_i}\nabla_{R_i}\ell_{ij}(R_i,R_j),
\end{equation}
where $\nabla V_i(R_i)=2\psi\big(A_iR_{d,i}\T R_i\big)$.

Since the interaction terms are smooth on the compact manifold $\SO\times\SO$, there exist constants $c_0,c_1,c_2>0$ such that, for all $i\in\V$, $j\in\Nc_i$, $R_i,R_j\in\SO$ and $\xi_i,\xi_j\in\R^3$,
\begin{align}
&|\ell_{ij}(R_i,R_j)|\le c_0,\qquad \|\nabla_{R_i}\ell_{ij}(R_i,R_j)\|\le c_1,\label{eq:bounds01}\\
&w_i\big|\Hess\ell_{ij}(R_i,R_j)[(\xi_i,\xi_j)]\big|\le c_2\big(w_i\|\xi_i\|^2+w_j\|\xi_j\|^2\big),\label{eq:bound2}
\end{align}
where $\Hess\ell_{ij}(R_i,R_j)[(\xi_i,\xi_j)]$ is given by \eqref{eq:hessdef} with $N=2$, $\Rb=(R_i,R_j)$ and $\xi=(\xi_i,\xi_j)$.

For $i\in\V$, let $\lambda_{i,1}\le\lambda_{i,2}\le\lambda_{i,3}$ denote the eigenvalues of the matrix $A_i$ of the private cost $V_i$ in \eqref{eq:private}.
\begin{theorem}\label{thm:unique}
Consider an attitude game with individual targets. Suppose that, for all $i\in\V$,
\begin{align}
&\kappa c_1d_i<\lambda_{i,1}+\lambda_{i,2},\qquad\kappa c_2d_i<\underline m_i,\label{eq:C2}\\
&(\lambda_{i,1}+\lambda_{i,2})(1+\cos\hat\rho_i)-2\kappa c_0d_i>\delta_i+\frac{\gamma_i\pi^2}{2},\label{eq:certgen}
\end{align}
where
\begin{align}
\hat\rho_i&=\arcsin\Big(\frac{\kappa c_1d_i}{\lambda_{i,1}+\lambda_{i,2}}\Big)\in[0,\pi/2),\label{eq:rhohat}\\
\underline m_i&=\lambda_{i,1}-\lambda_{i,3}+(\lambda_{i,2}+\lambda_{i,3})\cos\hat\rho_i.\label{eq:mi}
\end{align}
Let $\Rb^\ast$ be a global minimizer of $\Phi$. Then the following statements hold.
\begin{enumerate}
\item[(i)] At every critical point $\Rb$ of $\Phi$, each player $i\in\V$ satisfies $d(R_i,R_{d,i})\le\hat\rho_i$ or $d(R_i,R_{d,i})\ge\pi-\hat\rho_i$.
\item[(ii)] The profile $\Rb^\ast$ satisfies $d(R_i^\ast,R_{d,i})\le\hat\rho_i$ for all $i\in\V$, and is the only critical point of $\Phi$ with this property.
\item[(iii)] (SG) holds, so that $\Rb^\ast$ is the unique NE of $\Gamma$, and Theorems~\ref{thm:gas}--\ref{thm:smooth} apply.
\end{enumerate}
\end{theorem}
\proof{See Appendix~\ref{app:unique}.}

From Theorem~\ref{thm:unique}(i) and (ii), every critical point of $\Phi$ other than $\Rb^\ast$ has at least one player at an angle of at least $\pi-\hat\rho_i$ from its target, and \eqref{eq:certgen} makes this player eligible for a reset. The conditions in \eqref{eq:C2} do not involve $\delta_i$ and $\gamma_i$. For all sufficiently small $\kappa$, these conditions hold and the left-hand side of \eqref{eq:certgen} is positive, so that the designer can pick $\delta_i>0$ and $\gamma_i>0$ satisfying \eqref{eq:certgen}.

\subsection{Interactions affine in each player's own attitude}\label{sec:affine}
We now consider interactions that are affine in each player's own attitude. Such interactions can be expressed with trace functions, which arise naturally in relative-attitude and boresight interactions, as shown at the end of this subsection. As will be shown, the affine structure gives the best response of each player from one singular value decomposition, and its best-response gap in closed form. Specifically, for all $i\in\V$ and $j\in\Nc_i$,
\begin{equation}\label{eq:affl}
\ell_{ij}(R_i,R_j)=c_{ij}(R_j)-\tr\big(C_{ij}(R_j)R_i\big),
\end{equation}
where $c_{ij}:\SO\to\R$ and $C_{ij}:\SO\to\R^{3\times3}$ are smooth. Since the private cost \eqref{eq:private} has the same form, with $V_i(R_i)=\tr(A_i)-\tr(A_iR_{d,i}\T R_i)$, the cost \eqref{eq:cost} of player $i$ is affine in $R_i$, \textit{i.e.,}
\begin{align}
J_i(\Rb)&=\tr(A_i)+\kappa\sum_{j\in\Nc_i}c_{ij}(R_j)-\tr\big(B_i(\Rb_{\Nc_i})R_i\big),\label{eq:affine}\\
B_i(\Rb_{\Nc_i})&=A_iR_{d,i}\T+\kappa\sum_{j\in\Nc_i}C_{ij}(R_j).\label{eq:Bi}
\end{align}
From \eqref{eq:affine} and \eqref{eq:trace}, with $M=B_i(\Rb_{\Nc_i})$, one has
\begin{equation}\label{eq:gradaff}
\nabla_{R_i}J_i(\Rb)=2\psi\big(B_i(\Rb_{\Nc_i})R_i\big).
\end{equation}
Hence, from \eqref{eq:gradRJ} and \eqref{eq:dthJ}, the gradients used in the control laws are
\begin{align}
\nabla_{R_i}\Jh_i(x)&=2Q(\theta_i)\,\psi\big(B_i(\Tc_{\Nc_i}(x))\,\Tc_i(x)\big),\label{eq:gradRaff}\\
\nabla_{\theta_i}\Jh_i(x)&=2\Upsilon(\theta_i)\T\psi\big(B_i(\Tc_{\Nc_i}(x))\,\Tc_i(x)\big)+\gamma_i\theta_i.\label{eq:gradthaff}
\end{align}

From \eqref{eq:affine}, the best responses of player $i$ are the maximizers of $\tr\big(B_i(\Rb_{\Nc_i})R_i\big)$ over $R_i\in\SO$, \textit{i.e.,} the solutions of Wahba's problem \cite{wahba65}, which is solved by one singular value decomposition \cite{markley88}.
For $i\in\V$ and $\Rb_{\Nc_i}\in\SO^{d_i}$, suppose that $\det B_i(\Rb_{\Nc_i})>0$, and let
\begin{equation*}
B_i(\Rb_{\Nc_i})=U\Sigma V\T,\qquad U,V\in\SO,
\end{equation*}
where $\Sigma=\diag(\sigma_{i,1},\sigma_{i,2},\sigma_{i,3})$ and $\sigma_{i,1}\ge\sigma_{i,2}\ge\sigma_{i,3}>0$. The SVD solution \cite[Th.~1]{deruiter13} shows that the best response is unique and given by $\mathrm{br}_i(\Rb_{\Nc_i})=VU\T$, \textit{i.e.,} $\mathrm{BR}_i(\Rb_{\Nc_i})=\{\mathrm{br}_i(\Rb_{\Nc_i})\}$.
From \eqref{eq:NG} and \eqref{eq:affine}, and since $\mathrm{br}_i(\Rb_{\Nc_i})$ minimizes $J_i(\cdot,\Rb_{\Nc_i})$, the terms that do not depend on $R_i$ cancel in $\NGap_i(\Rb)$, so that
\begin{align*}
\NGap_i(\Rb)&=J_i(\Rb)-J_i\big(\mathrm{br}_i(\Rb_{\Nc_i}),\Rb_{\Nc_i}\big)\\
&=\tr\big(B_i(\Rb_{\Nc_i})\,\mathrm{br}_i(\Rb_{\Nc_i})\big)-\tr\big(B_i(\Rb_{\Nc_i})R_i\big).
\end{align*}
Since $\tr\big(B_i(\Rb_{\Nc_i})\,\mathrm{br}_i(\Rb_{\Nc_i})\big)=\tr\big(U\Sigma V\T VU\T\big)=\sigma_{i,1}+\sigma_{i,2}+\sigma_{i,3}$, one has, for all $R_i\in\SO$,
\begin{equation}\label{eq:NGaff}
\NGap_i(\Rb)=\sigma_{i,1}+\sigma_{i,2}+\sigma_{i,3}-\tr\big(B_i(\Rb_{\Nc_i})R_i\big).
\end{equation}

The following result exploits the closed form \eqref{eq:NGaff} of the best-response gap to obtain sufficient conditions that can be less conservative than those of Theorem~\ref{thm:unique}.
\begin{theorem}\label{thm:contr}
Consider an attitude game with individual targets. Let \eqref{eq:affl} hold, with $B_i$ in \eqref{eq:Bi}, and suppose that, for all $i\in\V$ and $\Rb_{\Nc_i}\in\SO^{d_i}$, $\det B_i(\Rb_{\Nc_i})>0$ and the singular values $\sigma_{i,1}\ge\sigma_{i,2}\ge\sigma_{i,3}$ of $B_i(\Rb_{\Nc_i})$ satisfy $\sigma_{i,2}+\sigma_{i,3}\ge\underline\sigma_i$, where $\underline\sigma_i>0$ satisfies
\begin{equation}\label{eq:margin}
2\underline\sigma_i>\delta_i+\frac{\gamma_i\pi^2}{2}.
\end{equation}
Suppose also that there exist $\beta_{ij}\ge0$, $i\in\V$, $j\in\Nc_i$, such that, for all $R_j,R_j'\in\SO$,
\begin{equation}\label{eq:lipB}
\|C_{ij}(R_j)-C_{ij}(R_j')\|_F\le\beta_{ij}\|R_j-R_j'\|_F,
\end{equation}
and that
\begin{equation}\label{eq:contr}
2\kappa\sum_{j\in\Nc_i}\beta_{ij}<\underline\sigma_i,\qquad i\in\V.
\end{equation}
Then $\Gamma$ has a unique NE $\Rb^\ast$, (SG) holds for this $\Rb^\ast$, and Theorems~\ref{thm:gas}--\ref{thm:smooth} apply.
\end{theorem}
\proof{See Appendix~\ref{app:contr}.}

Unlike Theorem~\ref{thm:unique}, Theorem~\ref{thm:contr} does not use the bounds \eqref{eq:bounds01}--\eqref{eq:bound2} on the interaction terms and their derivatives. Under the conditions of Theorem~\ref{thm:contr}, the best responses are unique, and the NE is exactly the fixed point of the map $\mathrm{br}(\Rb)=\big(\mathrm{br}_1(\Rb_{\Nc_1}),\ldots,\mathrm{br}_N(\Rb_{\Nc_N})\big)$ on $\SO^N$, which is a contraction, as will be shown in Appendix~\ref{app:contr}.

We now show that two common attitude interactions are of the form \eqref{eq:affl}, and give, for each of them, explicit conditions on $\kappa$ under which Theorem~\ref{thm:contr} applies.

\smallskip
\textbf{Relative-attitude interactions.} Each player trades the tracking of its own target against keeping prescribed relative attitudes. With $a_{ij}=a_{ji}>0$ and $D_{ij}\in\SO$ such that $D_{ji}=D_{ij}\T$, let
\begin{equation*}
\ell_{ij}(R_i,R_j)=\frac{a_{ij}}{2}\|R_i-R_jD_{ij}\|_F^2=a_{ij}\big(3-\tr(D_{ij}\T R_j\T R_i)\big).
\end{equation*}
The interaction $\ell_{ij}$ vanishes if and only if the relative attitude $R_j\T R_i$ equals $D_{ij}$. The special case where $D_{ij}=I_3$ for all $ \{i,j\}\in\Ec$, the interactions thus encourage neighboring players to have the same orientation. For these interactions, \eqref{eq:symm} holds with $w_i=1$, and \eqref{eq:affl} holds with $c_{ij}(R_j)=3a_{ij}$ and $C_{ij}(R_j)=a_{ij}D_{ij}\T R_j\T$, so that
\begin{equation*}
B_i(\Rb_{\Nc_i})=A_iR_{d,i}\T+\kappa\sum_{j\in\Nc_i}a_{ij}D_{ij}\T R_j\T.
\end{equation*}
Moreover, since $C_{ij}(R_j)-C_{ij}(R_j')=a_{ij}D_{ij}\T(R_j-R_j')\T$, one has $\|C_{ij}(R_j)-C_{ij}(R_j')\|_F=a_{ij}\|R_j-R_j'\|_F$, so that \eqref{eq:lipB} holds with $\beta_{ij}=a_{ij}$.

Let $\bar d_i=\sum_{j\in\Nc_i}a_{ij}$ be the weighted degree of player $i$. Since $\|D_{ij}\T R_j\T\|=1$, one has $\|B_i(\Rb_{\Nc_i})-A_iR_{d,i}\T\|\le\kappa\bar d_i$, and the singular values of $A_iR_{d,i}\T$ are the eigenvalues of $A_i$. Using Weyl's inequality for singular values \cite[Cor.~7.3.5]{horn13}, one can show that, if $\kappa\bar d_i<\lambda_{i,1}$, then $\det B_i(\Rb_{\Nc_i})>0$ and the singular values $\sigma_{i,1}\ge\sigma_{i,2}\ge\sigma_{i,3}$ of $B_i(\Rb_{\Nc_i})$ satisfy
\begin{equation*}
\sigma_{i,2}+\sigma_{i,3}\ge\underline\sigma_i:=\lambda_{i,1}+\lambda_{i,2}-2\kappa\bar d_i.
\end{equation*}
With this $\underline\sigma_i$ and $\beta_{ij}=a_{ij}$, \eqref{eq:contr} and \eqref{eq:margin} become $2\kappa\bar d_i<\underline\sigma_i$ and $2\underline\sigma_i>\delta_i+\gamma_i\pi^2/2$, which, together with $\kappa\bar d_i<\lambda_{i,1}$, hold if and only if
\begin{multline}\label{eq:kapparel}
4\kappa\bar d_i<\min\Big\{4\lambda_{i,1},\ \lambda_{i,1}+\lambda_{i,2},\\
2(\lambda_{i,1}+\lambda_{i,2})-\delta_i-\frac{\gamma_i\pi^2}{2}\Big\}.
\end{multline}
Thus, Theorem~\ref{thm:contr} applies if \eqref{eq:kapparel} holds for all $i\in\V$.

\smallskip
\textbf{Boresight interactions.} For the boresight interaction \eqref{eq:boresight}, \eqref{eq:affl} holds with $c_{ij}(R_j)=0$ and $C_{ij}(R_j)=-a_{ij}r_i(R_jr_j)\T$. With $s_i=\sum_{j\in\Nc_i}a_{ij}R_jr_j$ and $\bar d_i=\sum_{j\in\Nc_i}a_{ij}$, one has $\|s_i\|\le\bar d_i$ and
\begin{equation*}
B_i(\Rb_{\Nc_i})=A_iR_{d,i}\T-\kappa r_is_i\T.
\end{equation*}
Since $B_i$ depends on $\Rb_{\Nc_i}$ only through $s_i$, player $i$ needs only the vectors $\Tc_j(x)r_j$ from its neighbors, instead of $\Tc_j(x)$, to compute the gradients \eqref{eq:gradRaff}--\eqref{eq:gradthaff}, its best response and its reset gap at $x$. Moreover, since $C_{ij}(R_j)-C_{ij}(R_j')=-a_{ij}r_i\big((R_j-R_j')r_j\big)\T$ and $\|r_i\|=\|r_j\|=1$, one has $\|C_{ij}(R_j)-C_{ij}(R_j')\|_F=a_{ij}\|(R_j-R_j')r_j\|\le a_{ij}\|R_j-R_j'\|=(a_{ij}/\sqrt2)\|R_j-R_j'\|_F$, so that \eqref{eq:lipB} holds with $\beta_{ij}=a_{ij}/\sqrt2$.

Finally, $\|B_i(\Rb_{\Nc_i})-A_iR_{d,i}\T\|=\kappa\|r_is_i\T\|\le\kappa\bar d_i$. Hence, as for the relative-attitude interactions, if $\kappa\bar d_i<\lambda_{i,1}$, then $\det B_i(\Rb_{\Nc_i})>0$ and $\sigma_{i,2}+\sigma_{i,3}\ge\underline\sigma_i=\lambda_{i,1}+\lambda_{i,2}-2\kappa\bar d_i$. With this $\underline\sigma_i$ and $\beta_{ij}=a_{ij}/\sqrt2$, \eqref{eq:contr} and \eqref{eq:margin} become $\sqrt2\kappa\bar d_i<\underline\sigma_i$ and $2\underline\sigma_i>\delta_i+\gamma_i\pi^2/2$, which, together with $\kappa\bar d_i<\lambda_{i,1}$, hold if and only if
\begin{multline}\label{eq:kappabore}
\kappa\bar d_i<\min\Big\{\lambda_{i,1},\ \frac{\lambda_{i,1}+\lambda_{i,2}}{2+\sqrt2},\\
\frac14\Big(2(\lambda_{i,1}+\lambda_{i,2})-\delta_i-\frac{\gamma_i\pi^2}{2}\Big)\Big\}.
\end{multline}
Thus, Theorem~\ref{thm:contr} applies if \eqref{eq:kappabore} holds for all $i\in\V$.

%======================================================================
\section{Global attitude stabilization of a rigid body}\label{sec:single}
%=======================================
This section presents a side result, which is of interest in its own right. For a single player, \textit{i.e.,} $N=1$, there are no interaction terms, and the hybrid feedback of Section~\ref{sec:rigid} reduces to a hybrid feedback for the global attitude stabilization of a single rigid body. This feedback provides an alternative to the existing hybrid feedback approaches \cite{mayhew13,berkane17b,wang22}. Each reset moves the transformed attitude to the target. In this section, the weight is $w_1=1$, so that $\Phi=V_1$, and the index $1$ is dropped.

Define the attitude error $R_e=R_d\T R$. The cost is then $V(R)=\tr\big(A(I_3-R_d\T R)\big)=\tr\big(A(I_3-R_e)\big)$, whose unique global minimizer, and hence the unique NE, is $R_d$. Since $\min V=0$, one has $\NGap=V$, so that the reset gap \eqref{eq:mu} is
\begin{equation}\label{eq:musingle}
\mu(x)=\Jh(x)-\frac{\gamma\pi^2}{2},\qquad \Jh(x)=V\big(\Tc(x)\big)+\frac{\gamma}{2}\|\theta\|^2,
\end{equation}
where $\Tc(x)=RQ(\theta)$ and $Q(\theta)=\exp(\theta^\times)$, and the flow and jump sets \eqref{eq:C}--\eqref{eq:D} become
\begin{align*}
C&=\{x\in\X:\ \Jh(x)\le\delta+\gamma\pi^2/2\},\\
D&=\{x\in\X:\ \Jh(x)\ge\delta+\gamma\pi^2/2\}.
\end{align*}
Since, for $N=1$ and $\kappa=0$, \eqref{eq:Bi} reduces to $AR_d\T$, and $R_d\T\Tc(x)=R_eQ(\theta)$, the gradients \eqref{eq:gradRaff}--\eqref{eq:gradthaff} give the torque \eqref{eq:torque} and the flows of $\theta$
\begin{equation}\label{eq:single}
\begin{aligned}
\tau&=-2k\,Q(\theta)\,\psi\big(AR_eQ(\theta)\big)-K\omega,\\
\dot\theta&=-h\big(2\Upsilon(\theta)\T\psi\big(AR_eQ(\theta)\big)+\gamma\theta\big),
\end{aligned}
\end{equation}
with $\Upsilon$ in \eqref{eq:Ups}. Since $\mathrm{BR}=\{R_d\}$, \eqref{eq:resetval}, with $\tilde R_i$ replaced by $R\T R_d=R_e\T$, gives the reset
\begin{equation}\label{eq:resetsingle}
\theta^+=\begin{cases}0, & \alpha=0,\\[2pt]
\dfrac{\alpha}{\sin\alpha}\,\psi\big(R_e\T\big), & 0<\alpha<\pi,\\[6pt]
\pi u, & \alpha=\pi,\end{cases}
\end{equation}
where $\alpha=d(R,R_d)\in[0,\pi]$, and $u$ is a unit vector such that $R_eu=u$. Hence, $\|\theta^+\|=\alpha$, and the transformed attitude jumps to the target, \textit{i.e.,} $\Tc(x^+)=RQ(\theta^+)=R_d$. 

Moreover, since $\Phih=\Jh$ and $\Phi(R_d)=0$, one has $W=\Jh$ in \eqref{eq:W}, so that \eqref{eq:W2} becomes $W_2=\Jh+\omega\T M\omega/(2k)$.
\begin{proposition}\label{prop:single}
Let $N=1$ and let $\lambda_1\le\lambda_2\le\lambda_3$ be the eigenvalues of $A$. Then (SG), with $\Rb^\ast=R_d$, holds if and only if
\begin{equation}\label{eq:synsingle}
\delta+\frac{\gamma\pi^2}{2}<2(\lambda_1+\lambda_2).
\end{equation}
Moreover, under \eqref{eq:synsingle}, Theorems~\ref{thm:rigid} and~\ref{thm:smooth} apply with $\Rb^\ast=R_d$.
\end{proposition}
\proof{We show that (SG), with $\Rb^\ast=R_d$, is equivalent to \eqref{eq:synsingle}. For $N=1$, one has $\NGap=V$ and $\crit\Phi=\crit V$, so that (SG) requires $V(\bar R)>\delta+\gamma\pi^2/2$ at every critical point $\bar R\neq R_d$ of $V$. From Lemma~\ref{lem:single}(i), these critical points are $\bar R=R_d\Ra(\pi,v)$, where $v$ is a unit eigenvector of $A$, with $Av=\lambda v$. Since $\Ra(\pi,v)=2vv\T-I_3$, one has
\begin{equation*}
V(\bar R)=\tr\big(A(2I_3-2vv\T)\big)=2\big(\tr(A)-\lambda\big),
\end{equation*}
with $\lambda\in\{\lambda_1,\lambda_2,\lambda_3\}$, whose smallest value is $2(\lambda_1+\lambda_2)$. Hence, (SG) holds if and only if \eqref{eq:synsingle} holds. The last statement follows, since Assumption~\ref{ass:pot} holds with $w_1=1$ and $\Phi=V$, and, since $N=1$, Assumption~\ref{ass:loc} holds trivially.}

Note that condition \eqref{eq:synsingle} can always be met, and the conditions of Theorems~\ref{thm:unique} and~\ref{thm:contr} reduce to it for $N=1$. 
%In \cite{wang22}, the auxiliary state is an angle about a fixed axis, and it jumps to a minimizer of the potential over a finite set of angles. Hence, the transformed attitude can jump to $R_d$ only from finitely many attitudes. Here, the auxiliary state is a vector in $\R^3$, each reset moves the transformed attitude to the target, and \eqref{eq:synsingle} requires no design of an axis or a finite set. The reset to the target requires the minimizer of the cost, which is known for a single rigid body and, in a game, is replaced by the best response of each player.

%=========
\section{Simulation results}\label{sec:sim}
%=========
\subsection{Setup}\label{sec:simsetup}
We consider an attitude game with individual targets with $N=4$ players on the cycle graph with edges $\{1,2\}$, $\{2,3\}$, $\{3,4\}$ and $\{4,1\}$ ($d_i=2$). The interaction is the boresight interaction \eqref{eq:boresight} of Example~\ref{ex:boresight}, with $r_i=e_1$ and $a_{ij}=1$, and $A_i=\diag(1,2,4)$. The targets are
\begin{alignat*}{2}
R_{d,1}&=\Ra(\pi/6,e_1),&\qquad R_{d,2}&=\Ra\big(\pi/3,(e_1+e_2)/\sqrt2\big),\\
R_{d,3}&=\Ra(\pi/4,e_2),& R_{d,4}&=\Ra(\pi/2,e_3).
\end{alignat*}
The inertia matrices are taken as $M_1=\diag(1,1.2,0.9)$, $M_2=\diag(0.8,1,1.1)$, $M_3=\diag(1.2,0.9,1)$ and $M_4=\diag(1,1,1.3)$.
We use $\gamma_i=\delta_i=0.3$ and $\kappa=0.4$. Since $\lambda_{i,1}=1$, $\lambda_{i,1}+\lambda_{i,2}=3$ and $\bar d_i=2$, \eqref{eq:kappabore} holds, so that Theorem~\ref{thm:contr} applies. Hence, $\Gamma$ has a unique NE, (SG) holds, and Theorems~\ref{thm:gas}--\ref{thm:smooth} apply. We simulate the hybrid controller \eqref{eq:torque}, \eqref{eq:thetadyn} and compare it with the non-hybrid controller, given by \eqref{eq:torque} with $\theta\equiv0$.

The control gains are taken as $k_i=4$, $h_i=20$ and $K_i=4I_3$. 
%The flows are integrated by a Lie--Euler scheme with the step $\Delta t=2$\,ms. The jumps have priority over the flows. At each step, while $x\in D$, the players of $\mathcal P(x)$ in \eqref{eq:P} reset at the same time instant, and the flow step is taken once $x\notin D$.
Each run is simulated over the horizon $[0,60]$\,s. The convergence time is the first sampled time after which $\NGap(\Rb)$, evaluated in closed form from \eqref{eq:NGaff}, remains below $10^{-5}$ up to $t=60$\,s. Since $\NGap(\Rb)=0$ if and only if $\Rb$ is a NE, the Nash gap verifies the convergence without knowledge of the NE. 
\begin{comment}
The NE is
\begin{align*}
R_1^\ast&\approx\Ra\big(31.1^\circ,(0.959,-0.114,-0.261)\big),\\ R_2^\ast&\approx\Ra\big(63.5^\circ,(0.685,0.726,0.062)\big),\\ R_3^\ast&\approx\Ra\big(46.0^\circ,(-0.094,0.970,-0.226)\big),\\ R_4^\ast&\approx\Ra\big(102.2^\circ,(0.024,-0.022,0.999)\big),
\end{align*}
and $d(R_i^\ast,R_{d,i})\le12.5^\circ$ for all $i\in\V$. This NE is computed offline by iterating the best-response map $\mathrm{br}$ of Section~\ref{sec:affine}. The computed NE is not used by the controller and serves only to verify the convergence. 
\end{comment}

\begin{comment}
\subsection{Convergence from random initial conditions}\label{sec:simmc}
For the kinematic agents, we ran the hybrid feedback \eqref{eq:omega}, \eqref{eq:thetadyn} from $100$ initial conditions, with attitudes drawn independently from the uniform (Haar) distribution on $\SO$ and $\theta(0,0)=0$. All runs converged to the NE, with convergence times of at most $8.92$\,s. Each run had 3 or 4 individual resets, all at $t=0$.
\end{comment}

\subsection{Linearization at an undesired stationary profile}\label{sec:simlin}
The uncoupled game, with $\kappa=0$, has $4^4=256$ stationary profiles, in which each component $R_i$ is $R_{d,i}$ or $R_{d,i}\Ra(\pi,e_m)$, where $e_m$, $m\in\{1,2,3\}$, are the unit eigenvectors of $A_i$. We increase $\kappa$ from $0$ to $0.4$ in steps of $0.01$ and, at each step, solve $\nabla\Phi(\Rb)=0$ by Newton's method, starting from the profiles of the previous step. Each of the $256$ uncoupled profiles is thus continued to a unique stationary profile for $\kappa=0.4$, and the $256$ continued profiles are distinct. Only one of them is a NE, and every other one has Nash gap at least $4.64>\delta_i+\gamma_i\pi^2/2\approx1.78$. Let $\bar\Rb$ be the profile continued from $\big(R_{d,1},R_{d,2}\Ra(\pi,e_3),R_{d,3},R_{d,4}\big)$, with $e_3$ the eigenvector of the largest eigenvalue of $A_2$, whose Nash gap attains the value $4.64$.
\begin{comment}
\begin{align*}
\bar R_1&\approx\Ra\big(30.7^\circ,(0.977,0.075,-0.199)\big),\\ \bar R_2&\approx\Ra\big(179.6^\circ,(0.311,-0.360,0.879)\big),\\ \bar R_3&\approx\Ra\big(44.0^\circ,(-0.045,0.993,-0.107)\big),\\ \bar R_4&\approx\Ra\big(102.6^\circ,(0.027,-0.026,0.999)\big).
\end{align*}
\end{comment}

Recall that the potential is given by
\begin{equation*}
\Phi(\Rb)=\sum_{i=1}^{4}\tr\big(A_i(I_3-R_{d,i}\T R_i)\big)+\kappa\sum_{\{i,j\}\in\Ec}(R_ie_1)\T(R_je_1).
\end{equation*}
Let $\Hess\Phi(\bar\Rb)=[H_{ij}]\in\R^{12\times12}$, with the blocks $H_{ij}\in\R^{3\times3}$, $i,j\in\V$, which satisfy $H_{ji}=H_{ij}\T$. As a function of $R_i$, with $R_j=\bar R_j$ for $j\neq i$, the potential $\Phi$ equals $-\tr(B_iR_i)$ up to a constant, where $B_i:=A_iR_{d,i}\T-\kappa e_1\sum_{j\in\Nc_i}(\bar R_je_1)\T$. Hence, from \eqref{eq:trace} with $M=-B_i$ and from \eqref{eq:hessdef}, one has
\begin{align*}
H_{ii}&=\tr(B_i\bar R_i)I_3-\tfrac12\big(B_i\bar R_i+(B_i\bar R_i)\T\big),\\
H_{ij}&=-\kappa\,e_1^\times\bar R_i\T\bar R_je_1^\times,\qquad j\in\Nc_i,\\
H_{ij}&=0,\qquad j\notin\Nc_i\cup\{i\}.
\end{align*}
The blocks $H_{ij}$, $j\in\Nc_i$, are obtained from the term $\kappa(R_ie_1)\T(R_je_1)$ of $\Phi$, whose second derivative along $\bar\Rb e^{t\xi^\times}$ at $t=0$ contains the cross term $2\kappa(\bar R_i\xi_i^\times e_1)\T(\bar R_j\xi_j^\times e_1)=-2\kappa\,\xi_i\T e_1^\times\bar R_i\T\bar R_je_1^\times\xi_j=2\xi_i\T H_{ij}\xi_j$.

Let $\varsigma=(\varsigma_1,\ldots,\varsigma_4)$, with $\varsigma_i\in\R^3$ such that $R_i=\bar R_ie^{\varsigma_i^\times}$ and $\|\varsigma_i\|\le\pi$, $i\in\V$. For small $\|\varsigma\|$, one has $\dot\varsigma_i\approx\omega_i$ and, since $w_i=1$ and $\nabla\Phi(\bar\Rb)=0$, $\nabla_{R_i}J_i(\Rb)=\nabla_{R_i}\Phi(\Rb)\approx\sum_{j=1}^{4}H_{ij}\varsigma_j$. Hence, with $k=k_i=4$, the linearization at $(\bar\Rb,0)$ of the non-hybrid closed loop is, for $i\in\V$,
\begin{equation}\label{eq:lin}
\dot\varsigma_i=\omega_i,\qquad M_i\dot\omega_i=-k\sum_{j=1}^{4}H_{ij}\varsigma_j-K_i\omega_i.
\end{equation}
Computing the eigenvalues of $\Hess\Phi(\bar\Rb)$ numerically shows that it has a single negative eigenvalue, $\lambda=-2.37$, and that its other eigenvalues are positive. Hence, $\bar\Rb$ is a saddle point of $\Phi$, and the linearization \eqref{eq:lin} is unstable. Let $v=(v_1,\ldots,v_4)$, with $v_i\in\R^3$, be a unit eigenvector associated with $\lambda$.

Bounded disturbances that vanish asymptotically can make solutions converge to undesired equilibria, as shown in \cite{berkane18} for a smooth attitude observer. To illustrate this, we add to the torque of agent $i$, $i\in\V$, the disturbance
\begin{equation*}
\tau_{\mathrm d,i}=-2k|\lambda|\max\{0,1-\|\varsigma\|/\rho_0\}\sum_{j=1}^{4}v_iv_j\T\varsigma_j,
\end{equation*}
where $\rho_0=10^{-4}$. The disturbance $\tau_{\mathrm d}=(\tau_{\mathrm d,1},\ldots,\tau_{\mathrm d,4})$ acts only along $v$, is zero when $\|\varsigma\|\ge \rho_0$, and its norm is at most $k|\lambda|\rho_0/2<10^{-3}$. Since $\lambda<0$, one has $\tau_{\mathrm d,i}\approx2k\lambda\sum_{j=1}^{4}v_iv_j\T\varsigma_j$ for small $\|\varsigma\|$. Hence, applying this disturbance in \eqref{eq:lin} replaces $\Hess\Phi(\bar\Rb)$ by $\Hess\Phi(\bar\Rb)-2\lambda vv\T$, whose eigenvalues are those of $\Hess\Phi(\bar\Rb)$, with $\lambda$ replaced by $-\lambda$, and are thus all positive. The disturbance therefore locally exponentially stabilizes $(\bar\Rb,0)$ for the non-hybrid closed loop. Hence, a disturbance of arbitrarily small norm, obtained by decreasing $\rho_0$, can make the non-hybrid closed loop converge to $\bar\Rb$.

\subsection{Results}\label{sec:simrigid}
\begin{figure}[t]
\centering
\includegraphics[width=0.8\columnwidth]{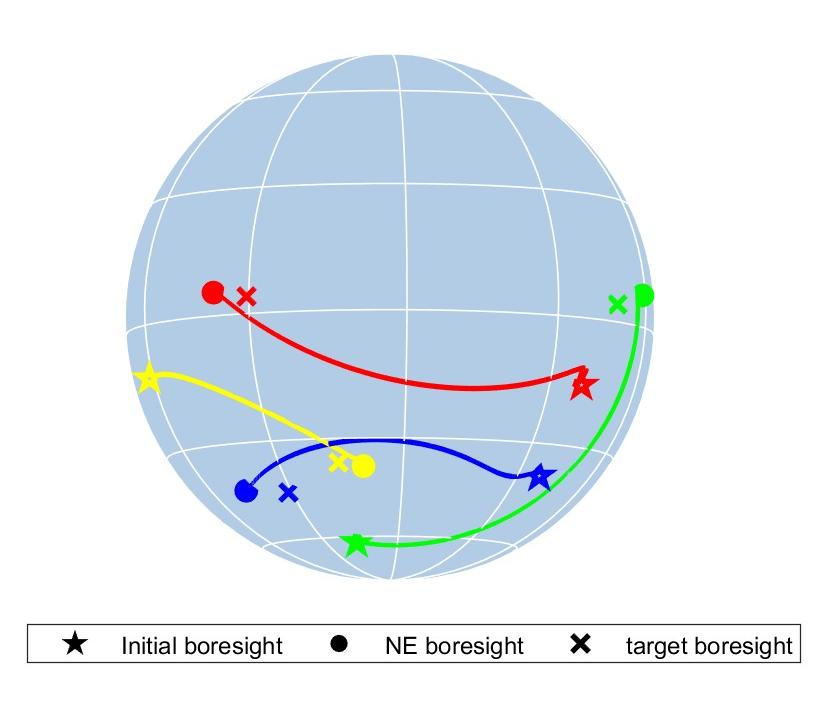}
\caption{Boresights $R_i(t)e_1$ of the rigid-body agents in one run from random attitudes and angular velocities, with $\theta(0,0)=0$.}
\label{fig:sphere}
\end{figure}
We first ran the hybrid controller from $100$ initial conditions with $\theta(0,0)=0$, in which the initial attitudes where drawn from a uniform distribution on $\SO$ and the initial angular velocities $\omega_i(0,0)$ with components drawn from the uniform distribution on $[-1,1]$. In all runs, the attitudes converged to the NE, with convergence times of at most $17.59$\,s. Fig.~\ref{fig:sphere} shows the boresights in one of these runs.
\begin{figure}[t]
\centering
\includegraphics[width=\columnwidth]{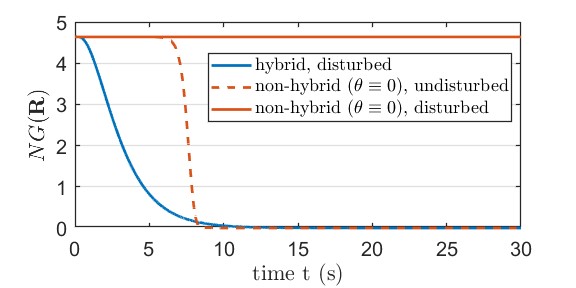}
\caption{Nash gap $NG(\Rb)$ for rigid-body agents started at rest, with $\theta(0,0)=0$, close to the non-NE stationary profile $\bar\Rb$, during the first $30$\,s.}
\label{fig:rigid}
\end{figure}
We next start the agents at rest, with $\theta(0,0)=0$, at $R_i(0,0)=\bar R_ie^{\epsilon v_i^\times}$, $i\in\V$, with $\epsilon=10^{-5}$. The results are shown in Fig.~\ref{fig:rigid}. Without disturbance, the non-hybrid controller stays close to the undesired equilibrium $\bar\Rb$ for some time and then leaves it to converge to the NE. With the disturbance $\tau_{\mathrm d}$, it converges to $(\bar\Rb,0)$, and $\tau_{\mathrm d}$ then vanishes as $t\to\infty$.
In both cases (with and without disturbance), the hybrid controller resets $\theta_2$ at $t=0$ and converges to the NE.

\section{Conclusion}\label{sec:concl}
%========================================
We have proposed a distributed hybrid feedback for NE seeking in weighted potential games on $\SO$, for kinematic and rigid-body agents, in which each player uses only its own cost and the data received from its neighbors, without locating the undesired stationary profiles. Under the synergy-gap condition, the NE is uniformly globally asymptotically stable, and the number of jumps is finite along every solution. For the rigid-body agents, a smoothing mechanism is introduced to generate continuous torques while preserving the stability properties for large enough filter gains. For attitude games with individual targets, explicit conditions that guarantee the synergy-gap condition and hence the uniqueness of the NE are provided. For a single player, \textit{i.e.,} $N=1$, the proposed feedback becomes a hybrid feedback for the global attitude stabilization of a single rigid body, in which each reset moves the transformed attitude to the target with a correction of minimum norm. 

The conditions in Section~\ref{sec:conditions} are sufficient and may be conservative. When the coupling is strong relative to the private costs, several NE may coexist, and unilateral resets may be insufficient to eliminate undesired equilibria. A direction for future work is to investigate whether neighboring players can escape such equilibria through decentralized, coordinated resets.

For general costs, evaluating the reset gap and computing a best response require player $i$ to solve the global minimization problem for $J_i(\cdot,\Tc_{\Nc_i}(x))$ over $\SO$. This computation uses only information from its neighbors but may be computationally demanding. The proposed scheme also assumes ideal, synchronous, and instantaneous communication between neighbors. Other directions for future work include developing less conservative criteria for verifying the synergy-gap condition, designing reset rules that accommodate communication delays and asynchronous updates, and extending the framework to games with time-varying targets and to games without a weighted potential.

%============
\appendix
%==============
\subsection{Proof of Lemma \ref{lem:aug}}\label{app:aug}
\textit{Item (i).} Since $J_i(\Rb)=J_i(R_i,\Rb_{\Nc_i})$ from Assumption~\ref{ass:loc}, \eqref{eq:Jhat} gives $\Jh_i(x)=J_i\big(\Tc_i(x),\Tc_{\Nc_i}(x)\big)+\gamma_i\|\theta_i\|^2/2$, which depends only on $x_i$ and $x_j$, $j\in\Nc_i$. Let the components $x_i$, $i\in\mathcal S$, be replaced by $x_i'$ one at a time. From \eqref{eq:wpot} and \eqref{eq:Phihat}, replacing $x_i$ changes $\Phih$ by $w_i$ times the change in $\Jh_i$. Since $\mathcal S$ is independent, the other replacements change neither $x_i$ nor $x_j$, $j\in\Nc_i$, so that this change is $\Jh_i(x')-\Jh_i(x)$. Summing over $i\in\mathcal S$ gives \eqref{eq:indep}.

\textit{Item (ii).} From \eqref{eq:indep} with $\mathcal S=\{i\}$, when only $x_i$ varies, the change in $\Phih$ equals the change in $w_i\Jh_i$. Hence, their gradients with respect to $R_i$ and $\theta_i$ coincide, \textit{i.e.,} \eqref{eq:gradPhih} holds.

Let $g_i=(\nabla_{R_i}J_i)(\Tc(x))$. To compute the gradients, consider an arbitrary motion in which only $x_i$ varies, with $\dot R_i=R_i\omega_i^\times$ as in \eqref{eq:kin} and $\dot\theta_i=\eta_i$, where $\omega_i,\eta_i\in\R^3$ are arbitrary. From the differential formula for the matrix exponential \cite{higham08},
\begin{align*}
&\frac{d}{dt}Q(\theta_i)=Q(\theta_i)\int_0^1e^{-s\theta_i^\times}\eta_i^\times e^{s\theta_i^\times}ds\\*
&=Q(\theta_i)\int_0^1\big(e^{-s\theta_i^\times}\eta_i\big)^\times ds=Q(\theta_i)\big(\Upsilon(\theta_i)\eta_i\big)^\times,
\end{align*}
where the second equality follows from $(S\eta_i)^\times=S\eta_i^\times S\T$ with $S=e^{-s\theta_i^\times}$, and the third from \eqref{eq:Ups}. Since $\omega_i^\times Q(\theta_i)=Q(\theta_i)\big(Q(\theta_i)\T\omega_i\big)^\times$, one has
\begin{align}
\frac{d}{dt}\Tc_i(x)&=R_i\omega_i^\times Q(\theta_i)+R_iQ(\theta_i)\big(\Upsilon(\theta_i)\eta_i\big)^\times\nonumber\\*
&=\Tc_i(x)\big(Q(\theta_i)\T\omega_i+\Upsilon(\theta_i)\eta_i\big)^\times.\label{eq:Tc_dot}
\end{align}
From \eqref{eq:chain}, the time derivative of $\Jh_i$, when only $x_i$ varies, is given by
\begin{equation}\label{eq:grad1}
\frac{d}{dt}\Jh_i(x)=\omega_i\T\nabla_{R_i}\Jh_i(x)+\eta_i\T\nabla_{\theta_i}\Jh_i(x).
\end{equation}
On the other hand, since $J_i(\Rb)=J_i(R_i,\Rb_{\Nc_i})$, \eqref{eq:Jhat} gives $\Jh_i(x)=J_i\big(\Tc_i(x),\Tc_{\Nc_i}(x)\big)+\gamma_i\|\theta_i\|^2/2$. Since $\Tc_{\Nc_i}(x)$ remains constant when only $x_i$ varies, differentiating $\Jh_i$, using \eqref{eq:chain} with the velocity of $\Tc_i(x)$ being $\big(Q(\theta_i)\T\omega_i+\Upsilon(\theta_i)\eta_i\big)$ as per \eqref{eq:Tc_dot}, yields
\begin{align}
\frac{d}{dt}\Jh_i(x)&=\big(Q(\theta_i)\T\omega_i+\Upsilon(\theta_i)\eta_i\big)\T g_i+\gamma_i\eta_i\T\theta_i \nonumber \\* 
&=\omega_i\T Q(\theta_i)g_i+\eta_i\T\big(\Upsilon(\theta_i)\T g_i+\gamma_i\theta_i\big).\label{eq:grad2}
\end{align}
Since $\omega_i$ and $\eta_i$ are arbitrary, comparing their coefficients in \eqref{eq:grad1} and \eqref{eq:grad2} yields \eqref{eq:gradRJ} and \eqref{eq:dthJ}.

\textit{Item (iii).} From \eqref{eq:gradPhih} and \eqref{eq:gradRJ}, $\nabla_{R_i}\Phih(x)=0$ if and only if $(\nabla_{R_i}J_i)(\Tc(x))=0$, since $Q(\theta_i)$ is non-singular. If $(\nabla_{R_i}J_i)(\Tc(x))=0$, then \eqref{eq:dthJ} gives $\nabla_{\theta_i}\Phih(x)=w_i\gamma_i\theta_i$. It follows that $x\in\crit\Phih$ if and only if $\theta=0$ and $(\nabla_{R_i}J_i)(\Tc(x))=0$ for all $i\in\V$. For $\theta=0$, one has $\Tc(x)=\Rb$. Since $\nabla_{R_i}\Phi=w_i\nabla_{R_i}J_i$ from \eqref{eq:wpot} and $w_i>0$, $\nabla_{R_i}J_i(\Rb)=0$ for all $i\in\V$ if and only if $\Rb\in\crit\Phi$. Hence, $\crit\Phih=(\crit\Phi)\times\{0\}$.

\textit{Item (iv).} Let $i\in\V$ and $x\in\X$. Since $J_i(\Rb)=J_i(R_i,\Rb_{\Nc_i})$, \eqref{eq:Jhat} gives $\Jh_i(x)=J_i\big(\Tc_i(x),\Tc_{\Nc_i}(x)\big)+\gamma_i\|\theta_i\|^2/2$. Hence, since $\gamma_i>0$, one has $\Jh_i(x)\ge\min_{R\in\SO}J_i\big(R,\Tc_{\Nc_i}(x)\big)$, with equality if and only if $\theta_i=0$ and $R_i\in\mathrm{BR}_i(\Tc_{\Nc_i}(x))$. Since $\Tc_{\Nc_i}(x)$ does not depend on $x_i$, this lower bound is the minimum of $\Jh_i(\cdot,x_{-i})$. Hence, $x$ is a NE of the game with costs $\Jh_i$ if and only if $\theta=0$ and $R_i\in\mathrm{BR}_i(\Rb_{\Nc_i})$ for all $i\in\V$, \textit{i.e.,} $\theta=0$ and $\Rb$ is a NE of $\Gamma$.

Moreover, since $w_i\gamma_i>0$, \eqref{eq:Phihat} gives $\Phih(x)\ge\Phi(\Tc(x))\ge\min_{\SO^N}\Phi$, where the first inequality is an equality if and only if $\theta=0$. For $\theta=0$, one has $\Tc(x)=\Rb$. Hence, $x$ is a global minimizer of $\Phih$ if and only if $\theta=0$ and $\Rb$ is a global minimizer of $\Phi$.\hfill$\blacksquare$

\subsection{Proof of Lemma \ref{lem:local}}\label{app:local}
As discussed after \eqref{eq:D}, $C$ and $D$ are closed. The flow map $F$ in \eqref{eq:H1flow} is smooth.

For $x\in D$, some $i\in\V$ satisfies $\mu_i(x)\ge\delta_i$, so that $\{i\}\in\Lambda(x)$. Since $\Psi_i(x)\neq\emptyset$, one has $G(x)\neq\emptyset$. From \eqref{eq:Gammai} and \eqref{eq:ThetaS}, every $\theta^+\in\Theta^+(x)$ satisfies $\|\theta_i^+\|\le\max\{\pi,\|\theta_i\|\}$ for all $i\in\V$. Hence, $G$ is locally bounded.

It remains to show that $G$ is outer semicontinuous, \textit{i.e.,} that its graph is closed \cite[Ch.~5]{goebel12}. Let $x^{(k)}=(\Rb^{(k)},\theta^{(k)})\to x$ and $x^{(k)+}=(\Rb^{(k)+},\theta^{(k)+})\to x^+=(\Rb^+,\theta^+)$, with $x^{(k)+}\in G(x^{(k)})$ for all $k\in\mathbb N$. Since there are finitely many nonempty independent sets, there exist such a set $\mathcal S$ and a subsequence, still indexed by $k$, such that $\mathcal S\in\Lambda(x^{(k)})$ and $x^{(k)+}\in G_{\mathcal S}(x^{(k)})$ for all $k$. Since $\mathcal S\subset I(x^{(k)})$, one has $\mu_i(x^{(k)})\ge\delta_i$ for all $i\in\mathcal S$. From \eqref{eq:G}, \eqref{eq:ThetaS} and \eqref{eq:Gammai}, $\Rb^{(k)+}=\Rb^{(k)}$ and $\theta_j^{(k)+}=\theta_j^{(k)}$ for $j\notin\mathcal S$, and, for $i\in\mathcal S$, $\|\theta_i^{(k)+}\|\le\pi$ and, for all $Y\in\SO$,
\begin{equation*}
J_i\big(R_i^{(k)}Q(\theta_i^{(k)+}),\Tc_{\Nc_i}(x^{(k)})\big)\le J_i\big(Y,\Tc_{\Nc_i}(x^{(k)})\big).
\end{equation*}
From the continuity of $\mu_i$, $J_i$, $Q$ and $\Tc$, letting $k\to\infty$ gives $\Rb^+=\Rb$, $\theta_j^+=\theta_j$ for $j\notin\mathcal S$, and, for $i\in\mathcal S$, $\mu_i(x)\ge\delta_i$ and $\theta_i^+\in\Psi_i(x)$. Thus, $\mathcal S\in\Lambda(x)$ and $x^+\in G_{\mathcal S}(x)\subset G(x)$. Hence, $G$ has a closed graph and is outer semicontinuous.\hfill$\blacksquare$

\subsection{Proof of Theorem \ref{thm:gas}}\label{app:gas}
From Lemma~\ref{lem:aug}(iv), and since $\Rb^\ast$ is the unique global minimizer of $\Phi$,  $x^\ast=(\Rb^\ast,0)$ is the unique global minimizer of $\Phih$, so that $W$ in \eqref{eq:W} is positive definite with respect to $\A_1$. From \eqref{eq:Wbounds}, $W$ is radially unbounded on $\X$. From \eqref{eq:flowdecrease} and \eqref{eq:jumpdecrease}, $W$ does not increase during the flows and decreases by at least $|\mathcal S|\underline\delta$ at a jump at which the players of $\mathcal S$ reset. Hence, $\A_1$ is stable, the solutions are bounded. Since $W\ge0$, the total number of individual resets along every solution is at most $W(x(0,0))/\underline\delta$. In particular, $j\le W(x(0,0))/\underline\delta$ for all $(t,j)\in\dom x$.

We now show that every maximal solution is complete. From \eqref{eq:C} and \eqref{eq:D}, every $x\in\X\setminus C$ satisfies $\mu_i(x)>\delta_i$ for some $i\in\V$, so that $x\in D$. Hence, $C\cup D=\X$. Since $D$ is closed and $F$ is smooth and tangent to $\X$, flowing is possible from every point of $C\setminus D$. Moreover, from \eqref{eq:G}, $G(D)\subset\X=C\cup D$, and the solutions are bounded. Hence, according to \cite[Prop.~6.10]{goebel12}, every maximal solution is complete. Since the number of jumps is finite, the domain of every maximal solution is unbounded in the $t$ direction.

For attractivity, let $x$ be a maximal solution, which is complete and bounded, hence precompact. Since, from Lemma~\ref{lem:local}, $\Hc_1$ satisfies the hybrid basic conditions, and $W$ strictly decreases at every jump, the invariance principle \cite[Th.~8.2]{goebel12} shows that $x$ approaches the largest weakly invariant subset of $W^{-1}(r)\cap\{(\Rb,\theta)\in C:\ \dot W=0\}$ for some $r\ge0$. As shown after \eqref{eq:flowdecrease}, $\dot W=-\Delta$ vanishes exactly on $\crit\Phih$, which, from Lemma~\ref{lem:aug}(iii), is the set of points $(\Rb,0)$ with $\Rb\in\crit\Phi$. Let $\bar\Rb\in(\crit\Phi)\setminus\{\Rb^\ast\}$. From (SG) and \eqref{eq:muR0}, there exists $i\in\V$ with $\mu_i(\bar\Rb,0)=\NGap_i(\bar\Rb)-\gamma_i\pi^2/2>\delta_i$, so that $(\bar\Rb,0)\notin C$. Since $x^\ast\in C$, one has $(\crit\Phih)\cap C=\{x^\ast\}$. Hence, $x(t,j)\to x^\ast$ as $t+j\to\infty$. Together with stability and completeness, this gives the global asymptotic stability of $\A_1$. Since $\Hc_1$ satisfies the hybrid basic conditions, it is nominally well-posed \cite[Th.~6.8]{goebel12}. The uniform global asymptotic stability of the compact set $\A_1$ then follows from \cite[Th.~7.12]{goebel12}.\hfill$\blacksquare$

\subsection{Proof of Theorem \ref{thm:rigid}}\label{app:rigid}
From \eqref{eq:W2}, $W_2$ is continuous, positive definite with respect to $\A_2$, and radially unbounded. Along the flows, using \eqref{eq:chain}, \eqref{eq:rigid}, \eqref{eq:thetaflow}, \eqref{eq:gradPhih} and $\omega_i\T(M_i\omega_i\times\omega_i)=0$, one obtains
\begin{align}
\dot W_2&=\sum_{i\in\V}w_i\Big(\omega_i\T\nabla_{R_i}\Jh_i-h_i\|\nabla_{\theta_i}\Jh_i\|^2+\frac{1}{k_i}\omega_i\T\tau_i\Big)\nonumber\\
&=-\sum_{i\in\V}w_i\Big(h_i\|\nabla_{\theta_i}\Jh_i\|^2+\frac{1}{k_i}\omega_i\T K_i\omega_i\Big)\le0,\label{eq:W2dot}
\end{align}
where the second equality follows from \eqref{eq:torque}. At a jump from $z\in D_2$, \eqref{eq:H2jump} leaves $\Rb$ and $\omega$ unchanged and gives $\theta^+\in\Theta^+_{\mathcal S}(x)$ for some $\mathcal S\in\Lambda(x)$. Hence, from \eqref{eq:jumpdecrease},
\begin{equation*}
W_2(z^+)-W_2(z)\le-|\mathcal S|\,\underline\delta.
\end{equation*}
Thus, $W_2$ does not increase along the solutions, which establishes the stability of $\A_2$ and the boundedness of the solutions. Moreover, since each individual reset decreases $W_2$ by at least $\underline\delta$, their total number is at most $W_2(z(0,0))/\underline\delta$.

The flow map of $\Hc_2$ is smooth, and its jump map acts on $\theta$ as that of $\Hc_1$. Thus, $\Hc_2$ satisfies the hybrid basic conditions, as in the proof of Lemma~\ref{lem:local}. Furthermore, since $C\cup D=\X$, as shown in the proof of Theorem~\ref{thm:gas}, one has $C_2\cup D_2=\mathcal Z$. Then, as in the proof of Theorem~\ref{thm:gas}, flowing is possible from every point of $C_2\setminus D_2$. Moreover, from \eqref{eq:H2jump}, the jump map sends $D_2$ into $\mathcal Z=C_2\cup D_2$, and the solutions are bounded. Hence, according to \cite[Prop.~6.10]{goebel12}, every maximal solution is complete. Since the number of jumps is finite, the domain of every maximal solution is unbounded in the $t$ direction.

For attractivity, let $z$ be a maximal solution, which is complete and bounded, hence precompact. Since $\Hc_2$ satisfies the hybrid basic conditions, and $W_2$ strictly decreases at every jump, the invariance principle \cite[Th.~8.2]{goebel12} shows that $z$ approaches the largest weakly invariant subset $\mathcal M$ of $W_2^{-1}(r)\cap\{(\Rb,\omega,\theta)\in C_2:\ \dot W_2(\Rb,\omega,\theta)=0\}$ for some $r\ge0$. From \eqref{eq:W2dot}, $\dot W_2=0$ implies $\omega=0$ and $\nabla_{\theta_i}\Jh_i=0$ for all $i\in\V$.

From each point of $\mathcal M$, there is a complete solution that remains in $\mathcal M$, and hence does not jump. Along such a solution, $\omega\equiv0$ implies $\dot\omega\equiv0$, so that, from \eqref{eq:rigid} and \eqref{eq:torque}, $\nabla_{R_i}\Jh_i=0$ for all $i\in\V$. From $\nabla_{R_i}\Jh_i=\nabla_{\theta_i}\Jh_i=0$ and \eqref{eq:gradPhih}, it follows that the component $x=(\Rb,\theta)$ of every point of $\mathcal M$ belongs to $(\crit\Phih)\cap C=\{x^\ast\}$. Since, moreover, $\omega=0$ on $\mathcal M$, one has $\mathcal M\subset\A_2$, and every maximal solution converges to $\A_2$.

Together with stability and completeness, this establishes the global asymptotic stability of $\A_2$. Since $\Hc_2$ satisfies the hybrid basic conditions, it is nominally well-posed, and the uniform global asymptotic stability of the compact set $\A_2$ then follows.\hfill$\blacksquare$

\subsection{Proof of Theorem \ref{thm:smooth}}\label{app:smooth}
Recall that $\nu_i=\max_{\Rb\in\SO^N}\|\nabla_{R_i}J_i(\Rb)\|$ and $\mathcal Z_\zeta=\{\zeta\in\R^{3N}:\ \|\zeta_i\|\le\nu_i,\ i\in\V\}$. Define $\hat g_i(x)=\nabla_{R_i}\Jh_i(x)$ and $\tilde\zeta_i=\zeta_i-\hat g_i(x)$, $i\in\V$, and let $\hat g$ and $\tilde\zeta$ be the vectors stacking $\hat g_i$ and $\tilde\zeta_i$, respectively. Since $Q(\theta_i)$ is a rotation, from \eqref{eq:gradRJ} one has $\|\hat g_i\|\le\nu_i$. From \eqref{eq:zeta}, one has $\frac{d}{dt}\|\zeta_i\|^2=-2k_{\zeta,i}(\|\zeta_i\|^2-\zeta_i\T\hat g_i)\le-2k_{\zeta,i}\|\zeta_i\|(\|\zeta_i\|-\nu_i)$, which is negative when $\|\zeta_i\|>\nu_i$. Since $\zeta$ does not jump, $\mathcal Z_\zeta$ is forward invariant. Define
\begin{equation}\label{eq:W3}
W_3(y)=W_2(z)+\frac{\varepsilon}{2}\|\tilde\zeta\|^2, 
\end{equation}
where $\varepsilon>0$. Since $x^\ast=(\Rb^\ast,0)$ is a critical point of $\Phih$, \eqref{eq:gradPhih} gives $\hat g(x^\ast)=0$. Hence, since $\mathcal Z_\zeta$ is compact, $W_3$ is continuous, positive definite with respect to $\A_3$ and radially unbounded on $\mathcal Y$.

At a jump from $y\in D_3$, $\omega$ and $\zeta$ do not change, and \eqref{eq:jumpdecrease} yields $W_2(z^+)-W_2(z)\le-|\mathcal S|\underline\delta$ for some nonempty $\mathcal S\in\Lambda(x)$. Moreover, $\|\tilde\zeta_i^+\|\le\|\zeta_i\|+\|\hat g_i(x^+)\|\le2\nu_i$ for all $i\in\V$. It follows from \eqref{eq:W3} that
\begin{align*}
W_3(y^+)-W_3(y)&=W_2(z^+)-W_2(z)+\frac{\varepsilon}{2}\big(\|\tilde\zeta^+\|^2-\|\tilde\zeta\|^2\big)\\*
&\le-|\mathcal S|\underline\delta+2\varepsilon\bar\nu,
\end{align*}
where $\bar\nu=\sum_{i\in\V}\nu_i^2>0$.

We choose $\varepsilon=\underline\delta/(4\bar\nu)$, so that $2\varepsilon\bar\nu=\underline\delta/2\le|\mathcal S|\underline\delta/2$. Hence, $W_3(y^+)-W_3(y)\le-|\mathcal S|\underline\delta/2$.

Along the flows, let $q=(\omega,\dot\theta)$. From \eqref{eq:C} and \eqref{eq:mueb}, every $x\in C$ satisfies $\gamma_i(\|\theta_i\|^2-\pi^2)/2\le\mu_i(x)\le\delta_i$, and hence $\|\theta_i\|^2\le\pi^2+2\delta_i/\gamma_i$, for all $i\in\V$. Hence, $C$ is bounded and, since it is closed, it is compact. Since $\hat g$ is smooth and $C$ is compact, there exists $L>0$ such that $\|\dot{\hat g}\|\le L\|q\|$ along the flows.

From \eqref{eq:W3} and the first equality in \eqref{eq:W2dot}, one has
\begin{align*}
\dot W_3&=\sum_{i\in\V}w_i\Big(\omega_i\T\nabla_{R_i}\Jh_i-h_i\|\nabla_{\theta_i}\Jh_i\|^2+\frac{1}{k_i}\omega_i\T\tau_i\Big)\\
&\quad+\frac{\varepsilon}{2}\frac{d}{dt}\|\tilde\zeta\|^2.
\end{align*}
From \eqref{eq:torquesmooth}, $\omega_i\T\nabla_{R_i}\Jh_i+\omega_i\T\tau_i/k_i=-\omega_i\T\tilde\zeta_i-\omega_i\T K_i\omega_i/k_i$, and, from \eqref{eq:zeta}, $\frac{d}{dt}\big(\|\tilde\zeta_i\|^2/2\big)=-\tilde\zeta_i\T\big(k_{\zeta,i}\tilde\zeta_i+\dot{\hat g}_i\big)$. Hence, with $\dot\theta_i=-h_i\nabla_{\theta_i}\Jh_i$, one has
\begin{align*}
\dot W_3&=-\sum_{i\in\V}w_i\Big(\omega_i\T\tilde\zeta_i+\frac{1}{h_i}\|\dot\theta_i\|^2+\frac{1}{k_i}\omega_i\T K_i\omega_i\Big)\\
&\quad-\varepsilon\sum_{i\in\V}\tilde\zeta_i\T\big(k_{\zeta,i}\tilde\zeta_i+\dot{\hat g}_i\big)\\
&\le-c\|q\|^2-\varepsilon\underline k_\zeta\|\tilde\zeta\|^2+(\bar w+\varepsilon L)\|\tilde\zeta\|\|q\|,
\end{align*}
where $\bar w=\max_{i\in\V}w_i$, $\underline k_\zeta=\min_{i\in\V}k_{\zeta,i}$, $c=\min_{i\in\V}\big(w_i\min\{\lambda_{\min}(K_i)/k_i,\,1/h_i\}\big)$ and $\lambda_{\min}(K_i)$ is the smallest eigenvalue of $K_i$.

Let $k_\zeta^\ast=(\bar w+\varepsilon L)^2/(c\varepsilon)$, which does not depend on the filter gains, and suppose that $\underline k_\zeta\ge k_\zeta^\ast$. From Young's inequality, $(\bar w+\varepsilon L)\|\tilde\zeta\|\|q\|\le\frac c2\|q\|^2+\frac{(\bar w+\varepsilon L)^2}{2c}\|\tilde\zeta\|^2$, and since $\underline k_\zeta\ge k_\zeta^\ast$, one has $\frac{(\bar w+\varepsilon L)^2}{2c}\le\frac{\varepsilon\underline k_\zeta}{2}$. Hence,
\begin{equation}\label{eq:W3dot}
\dot W_3\le-\frac c2\|q\|^2-\frac{\varepsilon\underline k_\zeta}{2}\|\tilde\zeta\|^2\le0.
\end{equation}
From \eqref{eq:W3dot} and the decrease of $W_3$ at jumps, $W_3$ does not increase along the solutions, which establishes the stability of $\A_3$ and the boundedness of the solutions. Moreover, since $W_3$ decreases by at least $\underline\delta/2$ at each jump, the number of individual resets is finite.

The flow map of $\Hc_3$ is smooth, and its jump map acts on $\theta$ as that of $\Hc_1$, so that $\Hc_3$ satisfies the hybrid basic conditions, as in the proof of Lemma~\ref{lem:local}. Since $C\cup D=\X$, as shown in the proof of Theorem~\ref{thm:gas}, one has $C_3\cup D_3=\mathcal Y$. Since $D_3$ is closed and $\mathcal Z_\zeta$ is forward invariant, flowing is possible from every point of $C_3\setminus D_3$, and, since $\zeta$ does not jump, the jump map sends $D_3$ into $\mathcal Y$. Since, moreover, the solutions are bounded and the number of individual resets is finite, according to \cite[Prop.~6.10]{goebel12}, the maximal solutions are complete, and their domains are unbounded in the $t$ direction.

For attractivity, let $y$ be a maximal solution, which is complete and bounded, hence precompact. Since $\Hc_3$ satisfies the hybrid basic conditions, and $W_3$ strictly decreases at every jump, the invariance principle \cite[Th.~8.2]{goebel12} shows that $y$ approaches the largest weakly invariant subset $\mathcal M_3$ of $W_3^{-1}(r)\cap\{y'\in C_3:\ \dot W_3(y')=0\}$ for some $r\ge0$. From \eqref{eq:W3dot}, $\dot W_3=0$ implies $\omega=0$, $\dot\theta=0$ and $\tilde\zeta=0$, and consequently $\nabla_{\theta_i}\Jh_i=0$ and $\zeta_i=\hat g_i$ for all $i\in\V$.

From each point of $\mathcal M_3$, there is a complete solution that remains in $\mathcal M_3$, and hence does not jump. Along such a solution, $\omega\equiv0$ implies $\dot\omega\equiv0$, so that, from \eqref{eq:rigid} and \eqref{eq:torquesmooth}, $\tau_i=-k_i\zeta_i=0$. Hence, $\zeta_i=0$ and $\hat g_i=\zeta_i=0$ for all $i\in\V$. Since, moreover, $\nabla_{\theta_i}\Jh_i=0$, \eqref{eq:gradPhih} implies that the component $x=(\Rb,\theta)$ of every point of $\mathcal M_3$ belongs to $(\crit\Phih)\cap C=\{x^\ast\}$. Since $\omega=0$ and $\zeta=0$ on $\mathcal M_3$, one has $\mathcal M_3\subset\A_3$, and every maximal solution converges to $\A_3$.

Together with stability and completeness, this establishes the global asymptotic stability of $\A_3$ relative to $\mathcal Y$. Since $\Hc_3$ satisfies the hybrid basic conditions, it is nominally well-posed, and the uniform global asymptotic stability of the compact set $\A_3$ relative to $\mathcal Y$ then follows.\hfill$\blacksquare$

%=====================================================================
\subsection{Properties of the private costs $V_i$}\label{app:single}
\begin{lemma}\label{lem:single}
For $i\in\V$, consider the private cost $V_i(R_i)=\tr\big(A_i(I_3-R_{d,i}\T R_i)\big)$ in \eqref{eq:private}. Let $\lambda_{i,1}\le\lambda_{i,2}\le\lambda_{i,3}$ be the eigenvalues of $A_i$. Then the following statements hold.
\begin{enumerate}
\item[(i)] The set of critical points of $V_i$ is given by $\crit V_i=\{R_{d,i}\}\cup\{R_{d,i}\Ra(\pi,v):v\in\mathscr E(A_i)\}$.
\item[(ii)] For all $R_i\in\SO$,
\begin{equation}\label{eq:Vbounds}
V_i(R_i)\ge(\lambda_{i,1}+\lambda_{i,2})\big(1-\cos d(R_i,R_{d,i})\big).
\end{equation}
\item[(iii)] For all $R_i\in\SO$, $\|\nabla V_i(R_i)\|\ge(\lambda_{i,1}+\lambda_{i,2})\sin d(R_i,R_{d,i})$.
\item[(iv)] If $d(R_i,R_{d,i})\le\rho\le\pi/2$, then, for all $\xi\in\R^3$,
\begin{equation}\label{eq:hessbound}
\Hess V_i(R_i)[\xi]\ge\big(\lambda_{i,1}-\lambda_{i,3}+(\lambda_{i,2}+\lambda_{i,3})\cos\rho\big)\|\xi\|^2.
\end{equation}
\end{enumerate}
\end{lemma}
\proof{Let $\bar A_i=\tr(A_i)I_3-A_i$. Its eigenvalues are $\lambda_{i,1}+\lambda_{i,2}\le\lambda_{i,1}+\lambda_{i,3}\le\lambda_{i,2}+\lambda_{i,3}$, all positive, so that $\bar A_i\succ0$. Define $S=R_{d,i}\T R_i=\Ra(\varphi,n)$, with $\varphi=d(R_i,R_{d,i})\in[0,\pi]$ and $n\in\mathbb S^2$, so that $V_i(R_i)=\tr\big(A_i(I_3-S)\big)$. Since $\bar A_i\succ0$, \cite[Lemma~2]{berkane17b} gives item (i) and also gives
\begin{equation}\label{eq:Vangle}
\tr\big(A_i(I_3-S)\big)=(1-\cos\varphi)\,n\T\bar A_in,
\end{equation}
where $n\T\bar A_in\in[\lambda_{i,1}+\lambda_{i,2},\lambda_{i,2}+\lambda_{i,3}]$, since $n\in\mathbb S^2$.

\textit{Item (ii).} Since $V_i(R_i)=\tr\big(A_i(I_3-S)\big)$, \eqref{eq:Vangle} and $n\T\bar A_in\ge\lambda_{i,1}+\lambda_{i,2}$ give \eqref{eq:Vbounds}.

\textit{Item (iii).} From \eqref{eq:trace}, with $M=-A_iR_{d,i}\T$, one has $\nabla V_i(R_i)=2\psi(A_iS)$. Hence, $\tr(A_iSn^\times)=-2n\T\psi(A_iS)=-n\T\nabla V_i(R_i)$. From \eqref{eq:Ra} and $(n^\times)^3=-n^\times$, one has $Sn^\times=\cos\varphi\,n^\times+\sin\varphi\,(n^\times)^2$. Since $A_i$ is symmetric, $\tr(A_in^\times)=0$, and, since $(n^\times)^2=nn\T-I_3$ and $\|n\|=1$, $\tr\big(A_i(n^\times)^2\big)=n\T A_in-\tr(A_i)=-n\T\bar A_in$. Therefore, $\tr(A_iSn^\times)=-\sin\varphi\,n\T\bar A_in$, so that
\begin{equation*}
n\T\nabla V_i(R_i)=\sin\varphi\,n\T\bar A_in.
\end{equation*}
Since $\|n\|=1$ and $\sin\varphi\ge0$, one has $\|\nabla V_i(R_i)\|\ge n\T\nabla V_i(R_i)\ge(\lambda_{i,1}+\lambda_{i,2})\sin\varphi$.

\textit{Item (iv).} From \eqref{eq:trace}, with $M=-A_iR_{d,i}\T$, one has, for all $\xi\in\R^3$,
\begin{equation}\label{eq:hess}
\Hess V_i(R_i)[\xi]=\tr(A_iS)\|\xi\|^2-\xi\T A_iS\xi.
\end{equation}
Since $V_i(R_i)=\tr(A_i)-\tr(A_iS)$, \eqref{eq:Vangle} gives $\tr(A_iS)=\tr(A_i)-(1-\cos\varphi)\,n\T\bar A_in$. Since $0\le\varphi\le\rho\le\pi/2$, one has $0\le1-\cos\varphi\le1-\cos\rho$, and, since $n\T\bar A_in\le\lambda_{i,2}+\lambda_{i,3}$, it follows that
\begin{align*}
\tr(A_iS)&\ge\tr(A_i)-(\lambda_{i,2}+\lambda_{i,3})(1-\cos\rho)\\
&=\lambda_{i,1}+(\lambda_{i,2}+\lambda_{i,3})\cos\rho.
\end{align*}
Moreover, since $A_i=A_i\T$ and $\|S\xi\|=\|\xi\|$, one has $\xi\T A_iS\xi=(A_i\xi)\T S\xi\le\|A_i\xi\|\|\xi\|\le\lambda_{i,3}\|\xi\|^2$. Hence, from \eqref{eq:hess}, one has $\Hess V_i(R_i)[\xi]\ge\big(\lambda_{i,1}-\lambda_{i,3}+(\lambda_{i,2}+\lambda_{i,3})\cos\rho\big)\|\xi\|^2$, which is \eqref{eq:hessbound}.}

\subsection{Proof of Theorem \ref{thm:unique}}\label{app:unique}
Throughout this proof, $\varphi_i=d(R_i,R_{d,i})\in[0,\pi]$ denotes the distance between the attitude of player $i$ and its target.

We first show item (i). Let $\Rb\in\crit\Phi$ and $i\in\V$. Since $\nabla_{R_i}\Phi=w_i\nabla_{R_i}J_i$ from \eqref{eq:wpot} and $w_i>0$, one has $\nabla_{R_i}J_i(\Rb)=0$. Hence, from \eqref{eq:gradJ}, one has $\nabla V_i(R_i)=-\kappa\sum_{j\in\Nc_i}\nabla_{R_i}\ell_{ij}(R_i,R_j)$. Since the sum has $d_i$ terms, each of norm at most $c_1$ from \eqref{eq:bounds01}, one has $\|\nabla V_i(R_i)\|\le\kappa c_1d_i$. Moreover, Lemma~\ref{lem:single}(iii) gives $\|\nabla V_i(R_i)\|\ge(\lambda_{i,1}+\lambda_{i,2})\sin\varphi_i$. Hence,
\begin{equation*}
\sin\varphi_i\le\frac{\kappa c_1d_i}{\lambda_{i,1}+\lambda_{i,2}}=\sin\hat\rho_i,
\end{equation*}
where the equality follows from \eqref{eq:rhohat}. Since $\varphi_i\in[0,\pi]$ and $\hat\rho_i\in[0,\pi/2)$, one obtains
\begin{equation}\label{eq:tworegion}
\varphi_i\le\hat\rho_i\quad\text{or}\quad\varphi_i\ge\pi-\hat\rho_i,
\end{equation}
which proves item (i).

We next show that $\NGap_i(\Rb)>\delta_i+\gamma_i\pi^2/2$ for all $\Rb\in\SO^N$ and $i\in\V$ such that $\varphi_i\ge\pi-\hat\rho_i$. Since $\min_{R_i'\in\SO}J_i(R_i',\Rb_{-i})\le J_i(R_{d,i},\Rb_{-i})$, \eqref{eq:NG} yields $\NGap_i(\Rb)\ge J_i(\Rb)-J_i(R_{d,i},\Rb_{-i})$. Hence, from \eqref{eq:cost} and $V_i(R_{d,i})=0$, one has
\begin{multline*}
\NGap_i(\Rb)\ge V_i(R_i)+\kappa\sum_{j\in\Nc_i}\big(\ell_{ij}(R_i,R_j)-\ell_{ij}(R_{d,i},R_j)\big).
\end{multline*}
In view of \eqref{eq:bounds01}, it follows that $\NGap_i(\Rb)\ge V_i(R_i)-2\kappa c_0d_i$. Moreover, $\varphi_i\ge\pi-\hat\rho_i$ gives $\cos\varphi_i\le\cos(\pi-\hat\rho_i)=-\cos\hat\rho_i$. Hence, Lemma~\ref{lem:single}(ii) gives $V_i(R_i)\ge(\lambda_{i,1}+\lambda_{i,2})(1+\cos\hat\rho_i)$. Therefore, from \eqref{eq:certgen}, one has
\begin{equation}\label{eq:fargap}
\NGap_i(\Rb)\ge(\lambda_{i,1}+\lambda_{i,2})(1+\cos\hat\rho_i)-2\kappa c_0d_i>\delta_i+\frac{\gamma_i\pi^2}{2}.
\end{equation}

We now show item (ii). Let $\mathcal B=\B_{\hat\rho_1}(R_{d,1})\times\cdots\times\B_{\hat\rho_N}(R_{d,N})$, with the balls $\B_\rho(\cdot)$ defined in Section~\ref{sec:prelim}. Since $\Rb^\ast$ is a global minimizer of $\Phi$, it is a NE. Hence, $\Rb^\ast\in\crit\Phi$ and $\NGap_i(\Rb^\ast)=0$ for all $i\in\V$. From \eqref{eq:fargap}, the second alternative in \eqref{eq:tworegion} is thus excluded at $\Rb^\ast$. Therefore, the first alternative holds, \textit{i.e.,} $d(R_i^\ast,R_{d,i})\le\hat\rho_i$ for all $i\in\V$, so that $\Rb^\ast\in\mathcal B$.

We then show that $\Rb^\ast$ is the only critical point of $\Phi$ in $\mathcal B$. For all $\Rb\in\mathcal B$ and $\xi=(\xi_1,\ldots,\xi_N)\in\R^{3N}$, from Lemma~\ref{lem:single}(iv) with $\rho=\hat\rho_i$, \eqref{eq:mi} and \eqref{eq:bound2}, it follows that $\Hess V_i(R_i)[\xi_i]\ge\underline m_i\|\xi_i\|^2$ and $w_i\big|\Hess\ell_{ij}(R_i,R_j)[(\xi_i,\xi_j)]\big|\le c_2\big(w_i\|\xi_i\|^2+w_j\|\xi_j\|^2\big)$. Since $j\in\Nc_i$ if and only if $i\in\Nc_j$, one has $\sum_{i\in\V}\sum_{j\in\Nc_i}w_j\|\xi_j\|^2=\sum_{j\in\V}d_jw_j\|\xi_j\|^2$, so that $\frac12\sum_{i\in\V}\sum_{j\in\Nc_i}\big(w_i\|\xi_i\|^2+w_j\|\xi_j\|^2\big)=\sum_{i\in\V}d_iw_i\|\xi_i\|^2$. Therefore, from \eqref{eq:potential},
\begin{equation}\label{eq:HessPhi}
\Hess\Phi(\Rb)[\xi]\ge\sum_{i\in\V}w_i\big(\underline m_i-\kappa c_2d_i\big)\|\xi_i\|^2.
\end{equation}
Since $\hat\rho_i<\pi/2$, each ball $\B_{\hat\rho_i}(R_{d,i})$, and hence $\mathcal B$, is geodesically convex \cite[Lemma~7]{hartley13}, so that the bound \eqref{eq:HessPhi} and the second condition in \eqref{eq:C2} imply that $\Phi$ is strictly geodesically convex on $\mathcal B$. Since $\Rb^\ast\in\mathcal B$ is a critical point of $\Phi$, it is the unique critical point of $\Phi$ in $\mathcal B$ \cite[Th.~11.21]{boumal23}, which proves item (ii).

Finally, we show item (iii). Let $\bar\Rb\in(\crit\Phi)\setminus\{\Rb^\ast\}$. From item (ii), some $i\in\V$ satisfies $d(\bar R_i,R_{d,i})>\hat\rho_i$. From item (i), this player satisfies $d(\bar R_i,R_{d,i})\ge\pi-\hat\rho_i$, and \eqref{eq:fargap} with $\Rb=\bar\Rb$ is \eqref{eq:synergy} for this $i$. Hence, (SG) holds.\hfill$\blacksquare$

\subsection{Proof of Theorem \ref{thm:contr}}\label{app:contr}
We first show that the cost of each player grows at least quadratically with the distance from its best response. Let $i\in\V$, $\Rb_{\Nc_i}\in\SO^{d_i}$ and $B_i=B_i(\Rb_{\Nc_i})$, with $U$, $V$ and $\Sigma$ as in Section~\ref{sec:affine}. Since $U\T U=I_3$, $B_i=(U\Sigma U\T)(VU\T)\T=P_iS_i\T$, with $P_i=U\Sigma U\T\succ0$ and $S_i=VU\T=\mathrm{br}_i(\Rb_{\Nc_i})$. From \eqref{eq:affine}, $B_i=P_iS_i\T$ and $S_i\T S_i=I_3$, one has
\begin{align}
J_i(Y,\Rb_{\Nc_i})-J_i(S_i,\Rb_{\Nc_i})&=\tr(B_iS_i)-\tr(B_iY)\nonumber\\
&=\tilde V_i(Y),\label{eq:Jtrace}
\end{align}
for all $Y\in\SO$, where $\tilde V_i(Y)=\tr\big(P_i(I_3-S_i\T Y)\big)$. The function $\tilde V_i$ is the private cost \eqref{eq:private} with $A_i$ replaced by $P_i=P_i\T\succ0$ and $R_{d,i}$ by $S_i$, so that Lemma~\ref{lem:single} applies to it, with $\lambda_{i,1}+\lambda_{i,2}$ replaced in item (ii) by $\sigma_{i,2}+\sigma_{i,3}$, the sum of the two smallest eigenvalues of $P_i=U\Sigma U\T$. By assumption, $\sigma_{i,2}+\sigma_{i,3}\ge\underline\sigma_i$. From \eqref{eq:normdist}, one has $\|Y-S_i\|^2=2\big(1-\cos d(Y,S_i)\big)$. Hence, from \eqref{eq:Jtrace} and Lemma~\ref{lem:single}(ii), one obtains
\begin{equation}\label{eq:fquad}
J_i(Y,\Rb_{\Nc_i})-J_i(S_i,\Rb_{\Nc_i})\ge\frac{\underline\sigma_i}{2}\|Y-S_i\|^2.
\end{equation}

We next show that the best-response map is a contraction, so that $\Gamma$ has a unique NE. For $\Rb_{\Nc_i}'\in\SO^{d_i}$, let $B_i'=B_i(\Rb_{\Nc_i}')$ and $S_i'=\mathrm{br}_i(\Rb_{\Nc_i}')$. From \eqref{eq:fquad} at $\Rb_{\Nc_i}$ with $Y=S_i'$ and at $\Rb_{\Nc_i}'$ with $Y=S_i$, and from the first equality in \eqref{eq:Jtrace}, one has
\begin{align*}
&\underline\sigma_i\|S_i-S_i'\|^2\le J_i(S_i',\Rb_{\Nc_i})-J_i(S_i,\Rb_{\Nc_i})\\
&\quad+J_i(S_i,\Rb_{\Nc_i}')-J_i(S_i',\Rb_{\Nc_i}')\\
&=\tr(B_iS_i)-\tr(B_iS_i')+\tr(B_i'S_i')-\tr(B_i'S_i)\\
&=\tr\big((B_i'-B_i)(S_i'-S_i)\big)\\
&=\kappa\sum_{j\in\Nc_i}\tr\big((C_{ij}(R_j')-C_{ij}(R_j))(S_i'-S_i)\big)\\
&\le\kappa\sum_{j\in\Nc_i}\beta_{ij}\|R_j-R_j'\|_F\|S_i'-S_i\|_F\\
&=2\kappa\sum_{j\in\Nc_i}\beta_{ij}\|R_j-R_j'\|\|S_i'-S_i\|,
\end{align*}
where the last three steps follow from \eqref{eq:Bi}, from the Cauchy--Schwarz inequality $|\tr(XZ)|\le\|X\|_F\|Z\|_F$ with \eqref{eq:lipB}, and from \eqref{eq:normdist}. Hence, dividing by $\|S_i-S_i'\|$ when $S_i\neq S_i'$, one has
\begin{equation}\label{eq:brlip}
\|\mathrm{br}_i(\Rb_{\Nc_i})-\mathrm{br}_i(\Rb_{\Nc_i}')\|\le2\kappa\underline\sigma_i^{-1}\sum_{j\in\Nc_i}\beta_{ij}\|R_j-R_j'\|,
\end{equation}
which holds trivially when $S_i=S_i'$. Taking the maximum over $i\in\V$ in \eqref{eq:brlip}, with $\|R_j-R_j'\|\le\max_{k\in\V}\|R_k-R_k'\|$, it follows from \eqref{eq:contr} that the map $\mathrm{br}=(\mathrm{br}_1,\ldots,\mathrm{br}_N)$ is a contraction on $\SO^N$ with respect to the metric $\max_{j\in\V}\|R_j-R_j'\|$. Since $\SO^N$ is compact, it is complete with respect to this metric. As the NE are the fixed points of $\mathrm{br}$, it follows from the Banach fixed-point theorem that $\Gamma$ has a unique NE, denoted $\Rb^\ast$.

We finally show that (SG) holds. Let $\bar\Rb\in(\crit\Phi)\setminus\{\Rb^\ast\}$. Since $\Rb^\ast$ is the unique NE, $\bar\Rb$ is not a NE, so that some $i\in\V$ satisfies $\bar R_i\neq S_i$, where $S_i=\mathrm{br}_i(\bar\Rb_{\Nc_i})$ and $P_i$ and $\tilde V_i$ are formed from $\bar\Rb_{\Nc_i}$ as in \eqref{eq:Jtrace}. Since $S_i$ minimizes $J_i(\cdot,\bar\Rb_{\Nc_i})$, \eqref{eq:NG} and \eqref{eq:Jtrace} with $Y=\bar R_i$ give $\NGap_i(\bar\Rb)=J_i(\bar R_i,\bar\Rb_{\Nc_i})-J_i(S_i,\bar\Rb_{\Nc_i})=\tilde V_i(\bar R_i)$. Moreover, since $\nabla_{R_i}J_i(\bar\Rb)=w_i^{-1}\nabla_{R_i}\Phi(\bar\Rb)=0$, \eqref{eq:Jtrace} shows that $\bar R_i$ is a critical point of $\tilde V_i$. Since $\bar R_i\neq S_i$, Lemma~\ref{lem:single}(i) gives $\bar R_i=S_i\Ra(\pi,v)$ for some unit eigenvector $v$ of $P_i$, so that $d(\bar R_i,S_i)=\pi$. Therefore, from Lemma~\ref{lem:single}(ii) and \eqref{eq:margin}, one has
\begin{equation*}
\NGap_i(\bar\Rb)\ge2(\sigma_{i,2}+\sigma_{i,3})\ge2\underline\sigma_i>\delta_i+\frac{\gamma_i\pi^2}{2}.
\end{equation*}
Hence, \eqref{eq:synergy} holds for this $i$.\hfill$\blacksquare$

\bibliographystyle{IEEEtran}
\bibliography{reference}

\end{document}